\pdfoutput=1
\documentclass[10pt,twocolumn,letterpaper]{article}

\usepackage[T1]{fontenc}
\usepackage[utf8]{inputenc}
\usepackage{amsmath,amsthm}
\usepackage{newtxtext,newtxmath}
\usepackage[letterpaper,margin=0.75in,columnsep=0.25in]{geometry}
\usepackage{bm}
\usepackage{graphicx}
\usepackage{array}
\usepackage{booktabs}
\usepackage[font=small,labelfont=bf]{caption}
\usepackage{subcaption}
\usepackage{algorithm}
\usepackage{algpseudocode}
\usepackage{comment}
\usepackage{balance}
\usepackage[numbers,sort&compress]{natbib}
\usepackage[hyphens]{url}
\usepackage[colorlinks=true,linkcolor=blue,citecolor=blue,urlcolor=blue]{hyperref}

\hypersetup{
  pdftitle={Robust Cross Subject EEG Decoding via Distributional Variance Modeling},
  pdfauthor={Tiehang Duan, Zadid Habib, Donald Adjeroh, Cui Tao, Dongxiao Zhu},
  pdfkeywords={EEG decoding, trustworthy learning, model robustness}}

\newtheorem{proposition}{Proposition}[section]

\newcommand{\ms}[2]{$#1{\scriptstyle\pm#2}$}

\title{Robust Cross Subject EEG Decoding via Distributional \\ Variance Modeling}

\author{%
  Tiehang Duan\textsuperscript{1,*},
  Al Zadid Sultan Bin Habib\textsuperscript{2},
  Donald A. Adjeroh\textsuperscript{2},
  Cui Tao\textsuperscript{3},
  Dongxiao Zhu\textsuperscript{4}}
\date{}

\begin{document}

\maketitle

%% Affiliations and contact details: unnumbered footnote at the bottom of the first column
\makeatletter
{\renewcommand{\thefootnote}{}%
\renewcommand{\@makefntext}[1]{\parindent=0pt\noindent#1}%
\footnotetext{%
\textsuperscript{1}Department of Computer Science, College of Computing, Grand Valley State University, Allendale, MI, United States. \par
\textsuperscript{2}Lane Department of Computer Science and Electrical Engineering, West Virginia University, Morgantown, WV, United States \par
\textsuperscript{3}Department of Artificial Intelligence and Informatics, Mayo Clinic, FL, United States \par
\textsuperscript{4}Department of Computer Science, Wayne State University, Detroit, MI, United States \par
\textsuperscript{*}Corresponding author: Tiehang Duan (\texttt{duant@gvsu.edu}).}}
\makeatother

\begin{abstract}
Latest progresses in brain computer interfaces (BCI) highlights the potential of deep learning for accurate interpretation of brain signals. The current challenges for further improvement of decoding performance involve: 1) substantial variability in signal patterns across different subjects which significantly impacts the model's performance on signals from unseen subjects; 2) unidentified sources of noise and corruptions pose challenge towards the robustness and generalization ability of the model; 3) the scale of brain signal datasets is usually limited owing to data gathering and labeling expenses, making it necessary to mitigate overfitting during the training process. Earlier studies employed data augmentation methods to address these challenges, which involves hand-crafted design of the augmentation operations based on human expertise, yielding sub-optimal performance. In this work, we perform parametric modeling of the variance lying in data distributions, and propose to lessen the sensitivity of the decoding model towards such data variance. To this end, we perform parametric modeling of the distributional neighborhood for the training data, and utilize the natural-gradient descent (NGD) for effective parametric estimation of the worst-case data distribution lying in the neighborhood of training data, given the advantages of NGD in tackling high-dimensional optimization problems. The EEG decoding model optimized with this parametrically evolved data distribution improves its robustness and generalization towards unseen noise and data corruptions under real world decoding scenarios. We performed extensive evaluation of the proposed approach on datasets covering both motor imagery and emotion recognition tasks, with different types of robustness settings. The model significantly outperforms competitive state-of-the-art comparison methods on these challenging decoding benchmarks.

\end{abstract}

\section{Introduction}
%% ===========================================================================

Neural networks have gained broad adoption within the domain of brain computer interfaces (BCI), with wide applications in the medical domain for tasks including mobility aids for physically challenged populations, monitoring of spikes and seizures during brain surgeries, and user experience enhancement for virtual reality devices. In rehabilitation, motor imagery BCIs translate imagined limb movements into control signals for orthoses, functional electrical stimulation or neurofeedback, supporting motor recovery after stroke, while emotion recognition from EEG enables affective computing and the monitoring of mental states. In these settings the decoder directly influences a patient's therapy or a user's interaction with a device, so its predictions must remain reliable for people and recording conditions that were not seen during training.

\begin{figure*}[t]
  \centering
  \includegraphics[width=0.95\textwidth]{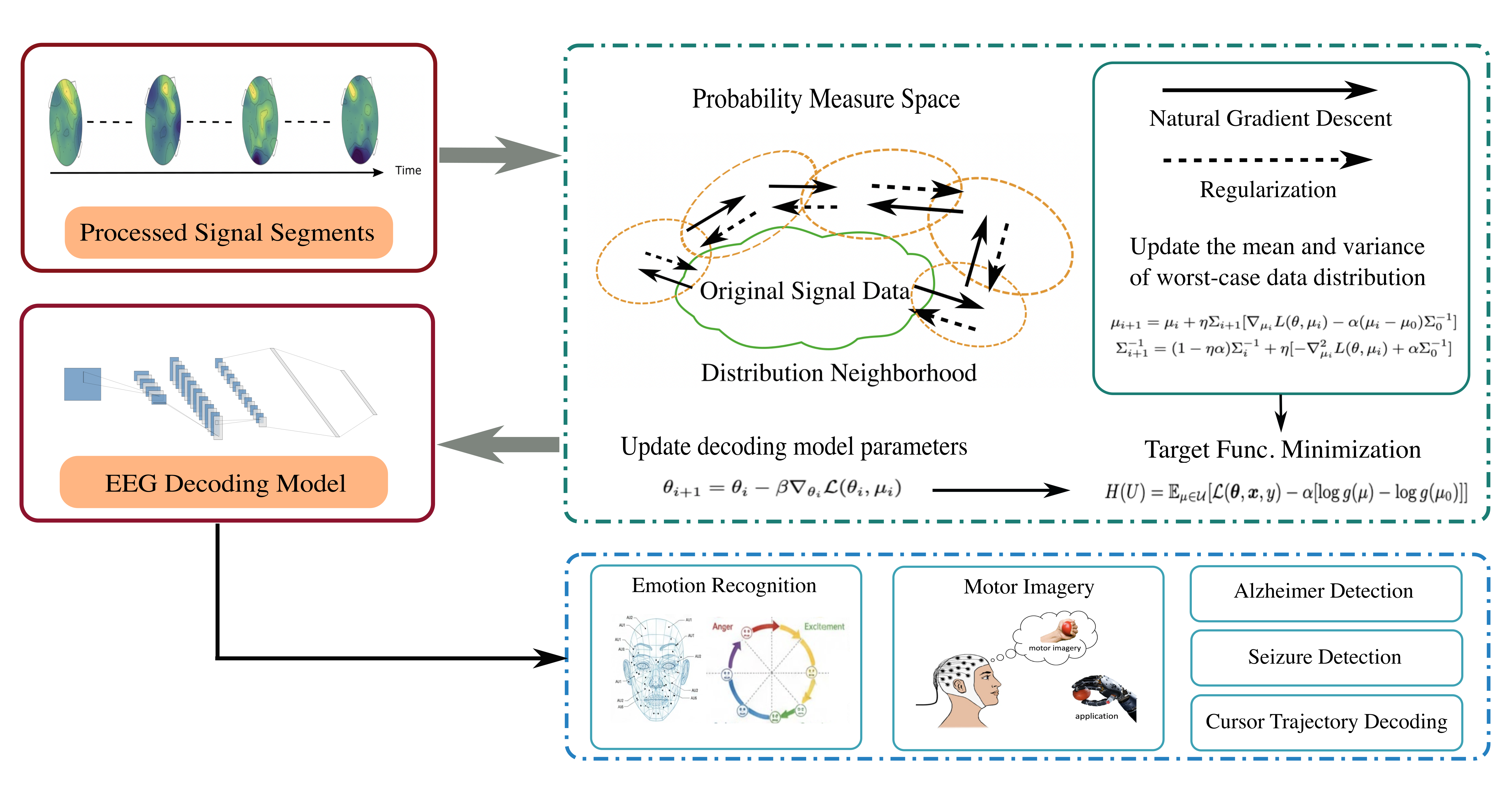}
  \caption{Illustration of robust cross subject EEG decoding with parametric modeling of distributional variance.}
  \label{fig:framework}
\end{figure*}

The EEG electrodes capture brain signals non-invasively from the scalp, and the recordings are subject to corruptions and variances from multiple sources, including muscle and ocular activity, the electronic equipment, changes in electrode contact and impedance, and environmental noise. Additionally, previous studies observed that the signal patterns of different subjects vary significantly from each other, owing to differences in anatomy, electrode placement and the mental strategies used to perform a task. Therefore, properly interpreting EEG signals is challenging, as the decoding model needs to adapt effectively to unseen subjects in cross-subject decoding scenarios, where collecting calibration data from every new user is time-consuming and often impractical. Moreover, the amount of labeled EEG data available for decoding is often limited due to the significant effort and cost involved in recording and labeling. Deep decoders with many parameters can easily overfit such small datasets, so it is important for the model to mitigate over-fitting during training. Inter-subject variability, unknown noise and corruptions, and limited labeled data thus jointly determine how trustworthy a decoder is once it is deployed.

Current widely adopted methods for improving generalization and robustness include data augmentation and synthetic data generation. Data augmentation aims to maintain reliable predictions under corruptions and distributional variances by training the decoder on transformed copies of the signals. Common EEG augmentation operations act in the spatial, temporal, or frequency domains, such as randomizing Fourier phases while preserving the power spectrum~\cite{schwabedal2018addressing}, removing narrow frequency bands~\cite{mohsenvand2020contrastive}, or shifting the signal in frequency~\cite{freer2020data}, but their design often relies on domain expertise, and the most effective operations and magnitudes depend on the dataset, the model and the training settings. Gradient-based automatic augmentation methods~\cite{rommel2022cadda,gudovskiy2021autodo,li2020dada} search for augmentation policies end to end, but the search adds considerable computational cost and remains restricted to a predefined set of transformations. Synthetic data generation uses generative adversarial networks (GANs)~\cite{habashi2023motor} and diffusion models~\cite{luo2025diffusion} to expand limited real-world datasets by mimicking their statistical properties, which can improve robustness and generalization. However, synthetic data may suffer from representativeness issues, bias propagation, and high computational cost. As it is generated from limited real data, it can amplify existing dataset biases and flaws, leading to inaccurate decoding results. In both strategies, the variations seen during training are specified implicitly, by a hand-picked set of transformations or by a generator fitted to the same scarce data, rather than modeled explicitly.

We propose to perform explicit parametric modeling of the distributional variances lying in EEG signals, and to optimize the model parameters based on the worst-case data distribution lying in the neighborhood of the training data. The neighborhood is defined by a divergence around the training distribution, for which we consider the Kullback--Leibler (KL) divergence and the R\'enyi form of the $\alpha$-divergence, and the decoder is trained to minimize its loss under the most adverse distribution in this neighborhood. As a result, the risk on any test distribution that stays within the neighborhood is controlled by the training objective, without specifying in advance which corruptions or subject-specific variations will occur. It is worth mentioning that identifying the worst-case data distribution is not trivial, given that the data distributions within the neighborhood of the training data lie in an infinite-dimensional space. To effectively tackle this problem, we parameterize the worst-case data distribution as a Gaussian distribution, with a sample-specific mean that captures the worst-case shift of each EEG segment and a variance that captures the magnitude of the perturbation along each channel and time step, and propose to utilize natural gradient descent (NGD) for effective inference of its mean and variance in the neighborhood of the training data distribution. NGD leads to fast convergence with dynamic adaptation of the data distribution parameters by incorporating the geometry information of the data distribution space, giving each channel--time entry its own step size. This parametric modeling and adaptation of the data distribution towards the worst-case distribution in the neighborhood is especially beneficial for robustness improvement in EEG decoding, allowing the model to adapt to unknown data variances and corruptions. Additionally, given that explicit estimation of the Fisher information matrix (FIM) could be computationally costly for calculating the natural gradients, we propose to estimate the mean and variance of the worst-case data distribution in the expectation parameter space, where the natural gradient reduces to an ordinary gradient. The resulting updates are closed-form and elementwise, and they reuse the input gradients from the backward pass that trains the decoder. Training with additive Gaussian noise is recovered when the distribution parameters are not updated, so the proposed method can be viewed as learning where, and by how much, the training signals should be perturbed. The overall workflow is presented in Figure~\ref{fig:framework}.

We conducted a comprehensive empirical assessment of the proposed method together with a theoretical analysis of its generalization ability. Theoretically, we show that the parametric neighborhood is well posed, that the robust objective approximately equals the mean loss plus a penalty on the variance of the loss, which controls the risk on unseen subjects whose data distribution lies within the neighborhood, and that the Gaussian restriction is exact to second order. Empirically, we evaluate cross-subject decoding under a leave-one-subject-out protocol on three public EEG datasets, BCI IV-2a~\cite{tangermann2012review}, the high gamma dataset~\cite{schirrmeister2017deep} and SEED~\cite{duan2013differential}, and compare with domain-specific augmentations, gradient-based automatic augmentations and robust training methods. The model robustness is evaluated against various common types of data corruptions in EEG signals due to electrode misplacement and unintended subject movements. Furthermore, we evaluated the effectiveness of the proposed approach on adversarial robustness with adversarial samples generated from widely used attack methods, including the Carlini \& Wagner (C\&W) attack~\cite{carlini2017towards} and the Projected Gradient Descent (PGD) attack~\cite{madry2018towards}. The major contributions of this work include the following:
\begin{itemize}
  \item We tackle the challenge of decoding noisy EEG signals with high variance by optimizing the EEG decoding model on the worst-case parametric data distribution in the neighborhood of the training data, defined through the KL divergence or the R\'enyi form of the $\alpha$-divergence.
  \item We devised a method to efficiently estimate the worst-case neighboring parametric data distribution based on natural gradient descent in the expectation parameter space, which avoids forming or inverting the Fisher information matrix, and conducted a detailed theoretical analysis which substantiates the effectiveness of the proposed approach for robustness and generalization improvements in challenging EEG decoding scenarios.
  \item We performed extensive empirical evaluations across multiple widely used EEG datasets for comprehensive robustness evaluation with both motor imagery and emotion recognition tasks.
\end{itemize}

%% ===========================================================================
\section{Related Work}
%% ===========================================================================

\subsection{Deep Learning for EEG Decoding}

Electroencephalography (EEG) decoding serves as a cornerstone in brain computer interface (BCI) related applications and has seen transformative advances utilizing models based on deep learning~\cite{craik2019deep,roy2019deep}. Earlier models~\cite{wang2018lstm} leveraged classic deep network architectures such as convolutional neural networks (CNN) and long short term memories (LSTM) to exploit the spatial-temporal structure of EEG data. Shallow and deep convolutional networks were shown to decode motor imagery end to end from raw signals~\cite{schirrmeister2017deep}, EEGNet introduced a compact architecture based on depthwise and separable convolutions that generalizes across BCI paradigms~\cite{lawhern2018eegnet}, and deep networks were used to identify the critical frequency bands and channels for emotion recognition~\cite{zheng2015investigating}. Convolutional and recurrent layers were further combined in cascade or in parallel to capture spatial and temporal dependencies jointly~\cite{zhang2018cascade}. These works laid the groundwork for end-to-end deep learning pipelines in EEG decoding. Subsequent research expanded to hybrid models incorporating different types of attention mechanisms, graph neural networks and transformers, which are better at capturing temporal dependencies and inter-channel correlation relationships. For example, a convolutional recurrent attention model focuses on the most informative signal segments for subject-independent decoding~\cite{zhang2019convolutional}, and dynamical graph convolutional networks learn the adjacency between electrodes for emotion recognition~\cite{song2020eeg}. \cite{hou2024gcns} presented GCNs-Net, a specific type of graph convolutional neural networks to reconstruct the Euclidean structure of electrodes' topological relationships. \cite{song2023eeg} built a hybrid convolutional transformer for motor imagery EEG decoding, and significantly outperforms CNN baselines. Recent works also utilized self-supervised learning for generalization improvement of the decoding model. Pretext tasks based on the temporal structure of the signal~\cite{banville2021uncovering} and contrastive objectives~\cite{cheng2020subject} learn representations from unlabeled recordings, and EEG foundation models pre-trained on large unlabeled corpora transfer to a range of downstream BCI tasks~\cite{jiang2024large,wang2025cbramod,yang2023biot}. \cite{li2024self} proposed a self-supervised contrastive learning framework which utilizes positive and negative augmented data sample pairs to align representations from different subjects. Similarly, \cite{liu2024self} introduced a self-supervised data augmentation strategy for emotion recognition based on EEG signal, which boosts generalization by simulating data of diverse emotional states. Despite these architectural advances, decoders are typically trained by empirical risk minimization on the pooled training subjects, and their accuracy still degrades on unseen subjects and under signal corruptions.

\subsection{Robustness and Generalization Improvement}

The significant inter-subject variance and noise corruption in EEG signals degrade classification performance, motivating robustness and generalization improvement strategies such as data augmentation~\cite{qiao2025self}, amplitude transformations~\cite{duan2023distributionally}, and adversarial training \cite{chen2024alignment}. Traditional approaches suppress artifacts through preprocessing methods such as independent component analysis (ICA)~\cite{delorme2004eeglab,xu2025robust}, wavelet transformations~\cite{hazrati2025decoding}, and spatial, temporal, or frequency-domain transformations~\cite{pei2021data}, as well as automated rejection of contaminated trials~\cite{jas2017autoreject} and dedicated removal of ocular artifacts~\cite{maddirala2016removal}. Such preprocessing targets known artifact types, and inappropriate filtering can itself distort the signal~\cite{decheveigne2019filters}. Recent work further incorporates entropy-based measures, such as multiscale fuzzy entropy, to reduce amplitude-dependent bias and improve robustness \cite{lim2024baseline}. Robustness has also been examined from the adversarial perspective: EEG decoders are vulnerable to small, carefully crafted perturbations~\cite{zhang2019vulnerability}, mirroring findings on image classifiers~\cite{goodfellow2015explaining}, and adversarial training with projected gradient descent~\cite{madry2018towards} or alignment-based variants~\cite{chen2024alignment} improves robustness at a considerable computational cost. Beyond worst-case perturbations of individual samples, corruption benchmarks~\cite{hendrycks2019benchmarking} measure the degradation under natural noise types, which is closer to the variations encountered in EEG recordings.

Given EEG datasets often have limited data resource, augmentation and representation learning are also widely used to mitigate overfitting. Systematic comparisons of time, frequency and spatial augmentations for EEG~\cite{lashgari2020data,rommel2022data} show that the most effective transformations differ across tasks and datasets, which has motivated automatic policy search~\cite{cubuk2019autoaugment,rommel2022cadda,gudovskiy2021autodo,li2020dada}. Generative methods, including GANs~\cite{habashi2023motor,hartmann2018eeggan} and diffusion models~\cite{luo2025diffusion}, enlarge training sets for improved generalization. Contrastive and self-supervised learning similarly learn invariant EEG representations that address inter-subject variability and signal non-stationarity \cite{shen2023contrastive,weng2025self}. Cross-subject and cross-session shifts have also motivated transfer learning~\cite{duan2020meta,jayaram2016transfer,zheng2016personalizing} and domain adaptation approaches \cite{duan2024retain}. Alignment methods reduce the shift by re-centering the covariance matrices of each subject in Riemannian~\cite{zanini2018transfer} or Euclidean space~\cite{he2020transfer}, and domain-adversarial training~\cite{ganin2016domain} learns features that do not discriminate between source and target subjects. Specifically, multi-source adaptation improves cross-subject emotion recognition and seizure prediction by selecting sources close to the target distribution~\cite{quan2023eeg}. Wasserstein distance-based approaches further reduce source-target shifts via adversarial learning on the Wasserstein matrix for motor imagery and depression detection~\cite{she2023improved}. Most adaptation methods, however, require data from the target subject during training.

Distributionally robust optimization (DRO) does not require target data: the model is trained against the worst-case distribution within an ambiguity set around the training distribution~\cite{rahimian2019distributionally}. Ambiguity sets defined by $f$-divergences~\cite{bental2013robust,duchi2021learning} relate the robust objective to variance regularization~\cite{gotoh2018robust,namkoong2017variance}, while Wasserstein ambiguity sets~\cite{blanchet2017quantifying,kuhn2019wasserstein} lead to adversarial training over input perturbations with certified guarantees~\cite{sinha2018certifying}. DRO has been applied to group shifts~\cite{sagawa2019distributionally}, fairness without demographic labels~\cite{hashimoto2018fairness} and, for EEG decoding, to evolving the training data with Wasserstein gradient flows~\cite{duan2023distributionally}. A key difficulty is that the inner maximization ranges over an infinite-dimensional space of distributions, and parametric adversaries such as generative models have been proposed to make it tractable~\cite{michel2021modeling}.

\subsection{Connection with Flat-minima Approaches}

Flat-minima optimization configures model parameters in the loss landscape towards locations where the curvature is minimal, which is linked to superior generalization and robustness in deep neural networks~\cite{hochreiter1997flat,keskar2017large,kwon2021asam}. Related instantiations include sharpness-aware minimization (SAM)~\cite{dai2023crucial,foret2021sharpness,wu2023crsam}, which approximates the worst-case loss within a fixed-radius neighborhood and effectively guides training toward regions of lower sharpness. Adaptive variants rescale the neighborhood according to the parameter scale~\cite{kwon2021asam} or the Fisher information~\cite{kim2022fisher}, and SAM has been derived as an optimal relaxation of the Bayes objective, in which the expected loss under a Gaussian distribution over the weights is relaxed to a maximum loss~\cite{mollenhoff2023sam}. Bayesian and variational methods based on the natural gradient~\cite{amari1998natural,martens2020new} likewise optimize a distribution rather than a point estimate, and can be implemented with little overhead over standard optimizers~\cite{khan2018fast,khan2023bayesian,zhang2018noisy}. On the input side, training with additive noise is equivalent to a Tikhonov regularization of the input gradients~\cite{bishop1995training}, and randomized smoothing uses Gaussian input noise to obtain certified robustness~\cite{cohen2019certified}.

The proposed approach is connected but fundamentally different from sharpness-aware minimization (SAM) in the following aspects. 1) Deterministic vs. probabilistic formulation: SAM operates within a fixed, deterministic neighborhood, which could be restrictive with the operations confined to a pre-defined ball. In contrast, the proposed method adopts a probabilistic framework that brings major benefits with the distributional neighborhood being more flexible and enabling the modeling of higher data variances. It also provides a more realistic modeling of the data distribution and yields stronger robustness towards unseen data corruptions. 2) SAM applies uniformly on model parameters, ignoring the fact that individual parameters exhibit different levels of importance and sensitivity. The proposed method, on the other hand, accounts for these variations by employing the natural gradient to adjust the parameters of the worst-case distribution individually for each channel--time entry, without explicit computation of the Fisher information matrix (FIM). 3) Parameter space vs. data space: SAM and its Bayesian counterparts perturb the model parameters, whereas the proposed method perturbs the data distribution, so that the learned worst-case distribution directly reflects variations of the EEG signal. Compared with Gaussian noise training and randomized smoothing, which fix the noise distribution in advance, the proposed method learns sample-specific shifts and a coordinate-wise variance of the perturbation, and recovers Gaussian noise training as a special case.

%% ===========================================================================
\section{Method}
%% ===========================================================================

We formalize robustness enhancement for EEG decoding as distributionally robust optimization (Sec.~\ref{sec:formulation}), restrict the worst case to a Gaussian family (Sec.~\ref{sec:parametric}) that is updated with natural gradients (Sec.~\ref{sec:ngd}), and analyze the resulting objective (Sec.~\ref{sec:theory}); the workflow of this Parametric Modeling of Data Variances (PMDV) framework is shown in Fig.~\ref{fig:framework}. Operations on vectors in $\mathbb{R}^d$ (products $\odot$, divisions $\oslash$, squares, inverses) are elementwise.

\subsection{Problem Formulation}
\label{sec:formulation}

Let $\mathcal{D}=\{(\bm{x}_j,y_j)\}_{j=1}^N$ be the EEG segments pooled from the training subjects, where $\bm{x}_j\in\mathbb{R}^d$ stacks the $d=C\times T$ channel--time entries of a segment and $y_j$ is its label, and let $\ell(\bm{\theta};\bm{x},y)$ be the loss of the decoder with parameters $\bm{\theta}$. Robustness towards unknown noise, corruptions and subject-specific variations is expressed as good performance on every data distribution $P$ in a neighborhood of the training distribution:
\begin{equation}
  \begin{gathered}
    \min_{\bm{\theta}\in\bm{\Theta}}\ \max_{P\in\mathcal{U}_\epsilon}\ \mathbb{E}_{(\bm{x},y)\sim P}\big[\ell(\bm{\theta};\bm{x},y)\big],\\
    \mathcal{U}_\epsilon=\big\{P:D(P\,\|\,\tilde{P}_0)\le\epsilon\big\},
  \end{gathered}
  \label{eq:dro}
\end{equation}
where $D$ is a divergence and $\epsilon$ the radius. The center cannot be the empirical distribution $P_0=\frac{1}{N}\sum_j\delta_{(\bm{x}_j,y_j)}$: it consists of point masses, so $D_{\mathrm{KL}}(P\|P_0)=\infty$ for every $P$ with a density. We instead use the Gaussian-smoothed empirical distribution $\tilde{P}_0=\frac{1}{N}\sum_j\mathcal{N}(\bm{x}_j,\Sigma_0)\otimes\delta_{y_j}$ with $\Sigma_0=\operatorname{diag}(\rho^2)$, where $\rho^2\in\mathbb{R}^d_{>0}$ is a nominal noise level ($\rho\to0$ recovers $P_0$); only the signal is perturbed. The penalized form of Eq.~\ref{eq:dro} is
\begin{equation}
  \min_{\bm{\theta}\in\bm{\Theta}}\ \max_{P}\ \mathbb{E}_{P}\big[\ell(\bm{\theta};\bm{x},y)\big]-\alpha\,D(P\,\|\,\tilde{P}_0),
  \label{eq:penalized}
\end{equation}
where the regularization strength $\alpha>0$ acts as an inverse radius. $\text{PMDV}_{\mathrm{KL}}$ uses $D=D_{\mathrm{KL}}$. $\text{PMDV}_\alpha$ uses the $\alpha$-divergence family in its R\'enyi form $D_\gamma$~\cite{vanerven2014renyi}, whose order we write as $\gamma\in(0,1)$ to avoid a clash with $\alpha$ (Amari's $\alpha$-divergence is a monotone transformation of $D_\gamma$ and induces the same neighborhoods). Since $D_\gamma\le D_{\mathrm{KL}}$~\cite{vanerven2014renyi}, a R\'enyi ball contains the KL ball of the same radius, so $\text{PMDV}_\alpha$ explores a wider neighborhood.

\subsection{Parametric Worst-case Distribution}
\label{sec:parametric}

The inner maximization ranges over an infinite-dimensional set of distributions. We restrict it to a Gaussian family that mirrors $\tilde{P}_0$: sample $j$ is assigned $U_j=\mathcal{N}(\bm{\mu}_j,\Sigma)$ with its own mean $\bm{\mu}_j\in\mathbb{R}^d$ and a diagonal covariance $\Sigma=\operatorname{diag}(\sigma^2)$ shared across samples, giving $P_{\bm{\mu},\sigma}=\frac{1}{N}\sum_j U_j\otimes\delta_{y_j}$. The means capture sample-specific worst-case shifts of the signal and $\sigma^2$ the variance of the perturbation along each channel--time coordinate. The reference $\tilde{P}_0$ corresponds to $\bm{\mu}_j=\bm{x}_j$, $\sigma^2=\rho^2$; we write $U_j^0=\mathcal{N}(\bm{x}_j,\Sigma_0)$. Since the divergence of the mixture is at most the average per-sample divergence (Proposition~\ref{prop:wellposed}), we maximize the tractable surrogate
\begin{equation}
  \begin{gathered}
    H=\frac{1}{N}\sum_{j=1}^{N}H_j,\\
    H_j=\mathbb{E}_{\tilde{\bm{x}}\sim U_j}\big[\ell(\bm{\theta};\tilde{\bm{x}},y_j)\big]-\alpha\,D(U_j\,\|\,U_j^0),
  \end{gathered}
  \label{eq:surrogate}
\end{equation}
which for $D=D_{\mathrm{KL}}$ is the target $H(U)$ of Fig.~\ref{fig:framework}. Both divergences have closed forms~\cite{gil2013renyi}; with $s^\gamma=\gamma\rho^2+(1-\gamma)\sigma^2$ and $\bm{\delta}_j=\bm{\mu}_j-\bm{x}_j$,
\begin{align}
  D_{\mathrm{KL}}(U_j\|U_j^0)&=\tfrac{1}{2}\textstyle\sum_k\big[\sigma_k^2/\rho_k^2+\delta_{jk}^2/\rho_k^2-1-\log(\sigma_k^2/\rho_k^2)\big],
  \label{eq:kl}\\
  D_\gamma(U_j\|U_j^0)&=\textstyle\sum_k\big[\frac{\gamma\delta_{jk}^2}{2s_k^\gamma}+\frac{1}{2(1-\gamma)}\log\frac{s_k^\gamma}{\sigma_k^{2(1-\gamma)}\rho_k^{2\gamma}}\big].
  \label{eq:renyi}
\end{align}
Expectations under $U_j$ use the reparameterization $\tilde{\bm{x}}=\bm{\mu}_j+\sigma\odot\bm{\xi}$, $\bm{\xi}\sim\mathcal{N}(\bm{0},\bm{I})$. With $\eta=0$ in the updates below, $U_j$ stays at $U_j^0$, i.e., training with additive Gaussian noise of variance $\rho^2$; PMDV departs from this baseline only through the learned shifts $\bm{\delta}_j$ and variances $\sigma^2$. The family models additive variability of the signal, not structured transformations such as channel re-mapping.

\subsection{Natural-gradient Updates}
\label{sec:ngd}

Each $U_j$ is an exponential family with natural parameters $\phi_j=(\phi_{j1},\phi_{j2})$, where $\phi_{j1}=\bm{\mu}_j/\sigma^2$ and $\phi_{j2}=-1/(2\sigma^2)$, expectation parameters $\lambda_j=(\bm{\mu}_j,\ \bm{\mu}_j\odot\bm{\mu}_j+\sigma^2)$ and Fisher information $F(\phi_j)=\partial\lambda_j/\partial\phi_j$. Hence the natural gradient~\cite{amari1998natural} is $F(\phi_j)^{-1}\nabla_\phi H_j=\nabla_\lambda H_j$~\cite{khan2023bayesian}, the ordinary gradient with respect to the expectation parameters, and the Fisher matrix is never formed or inverted. Writing the ascent step $\phi_j\leftarrow\phi_j+\eta\nabla_\lambda H_j$ in terms of $(\bm{\mu}_j,\sigma^2)$ via $\nabla_{\lambda_1}=\nabla_{\bm{\mu}}-2\bm{\mu}\odot\nabla_{\sigma^2}$ and $\nabla_{\lambda_2}=\nabla_{\sigma^2}$ gives
\begin{equation}
  \begin{aligned}
    \sigma_{\mathrm{new}}^{-2}&=\sigma^{-2}-2\eta\nabla_{\sigma^2}H_j,\\
    \bm{\mu}_{j,\mathrm{new}}&=\bm{\mu}_j+\eta\,\sigma_{\mathrm{new}}^2\odot\nabla_{\bm{\mu}_j}H_j,
  \end{aligned}
  \label{eq:ngd}
\end{equation}
where the loss gradients follow from Bonnet's and Price's theorems~\cite{khan2023bayesian}: the gradient of $\mathbb{E}_{U_j}[\ell]$ with respect to $\bm{\mu}_j$ is $\mathbb{E}_{U_j}[\nabla_{\tilde{\bm{x}}}\ell]$, and with respect to $\sigma^2$ it is $\frac{1}{2}\mathbb{E}_{U_j}[\operatorname{diag}(\nabla_{\tilde{\bm{x}}}^2\ell)]$. PMDV applies Eq.~\ref{eq:ngd} block-wise (Algorithm~\ref{alg:pmdv}): $K$ steps on the per-sample means with $\sigma$ fixed, each an exact natural-gradient step for the mean block (whose Fisher information is $\Sigma^{-1}$), then one step on the shared precision with the mini-batch average of $\nabla_{\sigma^2}H_j$. With Eq.~\ref{eq:kl}, the $\text{PMDV}_{\mathrm{KL}}$ updates are
\begin{align}
  \bm{\mu}_j&\leftarrow\bm{\mu}_j+\eta\,\sigma^2\odot\big[\bm{g}_j-\alpha\,\bm{\delta}_j\oslash\rho^2\big],
  \label{eq:mu}\\
  \sigma^{-2}&\leftarrow(1-\eta\alpha)\,\sigma^{-2}+\eta\big[-\hat{\bm{h}}+\alpha\rho^{-2}\big],
  \label{eq:prec}
\end{align}
where $\bm{g}_j=\mathbb{E}_{U_j}[\nabla_{\tilde{\bm{x}}}\ell(\bm{\theta};\tilde{\bm{x}},y_j)]$ and $\hat{\bm{h}}$ estimates the batch-averaged diagonal input curvature. These are the updates of Fig.~\ref{fig:framework} in diagonal form with $\bm{\mu}_0=\bm{x}_j$, i.e., the Bayesian learning rule for a Gaussian with a Gaussian prior~\cite{khan2023bayesian} applied to the data perturbation, with ascent instead of descent. For $\text{PMDV}_\alpha$, Eq.~\ref{eq:renyi} replaces $\bm{\delta}_j\oslash\rho^2$ in Eq.~\ref{eq:mu} by $\gamma\,\bm{\delta}_j\oslash s^\gamma$ and $\alpha\rho^{-2}$ in Eq.~\ref{eq:prec} by $\alpha[(s^\gamma)^{-1}-\gamma(1-\gamma)\,\overline{\bm{\delta}^2}\oslash(s^\gamma)^2]$, where the bar is the mini-batch average; both reduce to the KL updates as $\gamma\to1$.

Exact diagonal input Hessians are expensive for $d$ inputs; following~\cite{khan2018fast}, we use the squared-gradient estimate
\begin{equation}
  \hat{\bm{h}}=\frac{1}{B}\sum_{j=1}^{B}\tilde{\bm{g}}_j\odot\tilde{\bm{g}}_j,\qquad
  \tilde{\bm{g}}_j=\nabla_{\tilde{\bm{x}}}\ell(\bm{\theta};\tilde{\bm{x}}_j,y_j),
  \label{eq:hhat}
\end{equation}
over a mini-batch of $B$ samples, which reuses the input gradients of Eq.~\ref{eq:mu}. For the cross-entropy loss it equals the expected diagonal input Hessian when $y$ is drawn from the decoder's predictive distribution (Fisher identity), and with observed labels it is a non-negative surrogate.

Because the inner problem is a maximization, curvature enters Eq.~\ref{eq:prec} with a negative sign, so a first-order step can make $\sigma^{-2}$ non-positive. Writing Eq.~\ref{eq:prec} as $\sigma^{-2}\leftarrow\sigma^{-2}+\eta G$ with $G=\alpha(\rho^{-2}-\sigma^{-2})-\hat{\bm{h}}$ (modified as above for $\text{PMDV}_\alpha$), we use the positivity-preserving form~\cite{lin2020handling}
\begin{equation}
  \begin{split}
    \sigma^{-2}&\leftarrow\tfrac{1}{2}\,\sigma^{-2}\odot\big[1+(1+\eta\,G\odot\sigma^2)^2\big]\\
    &=\sigma^{-2}+\eta G+\tfrac{\eta^2}{2}\,G\odot G\odot\sigma^2,
  \end{split}
  \label{eq:pos}
\end{equation}
which is positive for any $G$, has the same fixed points as Eq.~\ref{eq:prec}, and differs from it only by an $O(\eta^2)$ term. The preconditioner $\sigma^2$ gives each channel--time entry its own step size, so coordinates along which the decoder is flat receive larger perturbations; the decoder parameters $\bm{\theta}$ are trained with first-order updates on samples from the current worst case. We use $\rho=0.1$ for every coordinate (on the normalized signal scale of Sec.~\ref{sec:setup}) and $\gamma=0.5$; $\eta$, $\alpha$ and $K$ are listed with the model settings.

\begin{algorithm}[h]
  \caption{Decoding with Worst-case Data Distribution (PMDV)}
  \label{alg:pmdv}
  \small
  \begin{algorithmic}[1]
    \Require training set $\mathcal{D}$, decoder $\bm{\theta}$, learning rate $\beta$, distribution update rate $\eta$, regularization strength $\alpha$, noise level $\rho^2$, mini-batches $M$, distribution updates $K$ per mini-batch, divergence $D\in\{D_{\mathrm{KL}},D_\gamma\}$
    \State $\sigma^2\leftarrow\rho^2$ \Comment{shared diagonal covariance}
    \For{$n=1$ to $M$}
      \State sample a mini-batch $\{(\bm{x}_j,y_j)\}_{j=1}^B$; set $\bm{\mu}_j\leftarrow\bm{x}_j$
      \For{$i=1$ to $K$}
        \State draw $\tilde{\bm{x}}_j=\bm{\mu}_j+\sigma\odot\bm{\xi}_j$ with $\bm{\xi}_j\sim\mathcal{N}(\bm{0},\bm{I})$
        \State $\ell_j\leftarrow\ell(\bm{\theta};\tilde{\bm{x}}_j,y_j)$; $\tilde{\bm{g}}_j\leftarrow\nabla_{\tilde{\bm{x}}}\ell_j$ \Comment{one backward pass}
        \State $\bm{\theta}\leftarrow\bm{\theta}-\beta\,\nabla_{\bm{\theta}}\frac{1}{B}\sum_j\ell_j$ \Comment{decoder step}
        \State update $\bm{\mu}_j$ by Eq.~\ref{eq:mu} with $\bm{g}_j=\tilde{\bm{g}}_j$ ($D_\gamma$: modified form)
      \EndFor
      \State update $\sigma^{-2}$ by Eq.~\ref{eq:pos} with $\hat{\bm{h}}$ from Eq.~\ref{eq:hhat} \Comment{precision step}
    \EndFor
  \end{algorithmic}
\end{algorithm}

\subsection{Theoretical Analysis}
\label{sec:theory}

We show that the parametric neighborhood is well posed, characterize the robust objective, and show that the Gaussian restriction is exact to second order. We assume that $\ell$ has finite exponential moments under $\tilde{P}_0$, which holds for bounded losses and for the cross-entropy of a Lipschitz decoder, as $\tilde{P}_0$ has Gaussian tails. The assumption ensures that $\mathbb{E}_{\tilde{P}_0}[e^{\ell/\alpha}]$ is finite for every $\alpha>0$, so that the worst-case distributions below exist.

\begin{proposition}[Well-posed neighborhood]
\label{prop:wellposed}
For all $\bm{\mu},\sigma$ and $D\in\{D_{\mathrm{KL}},D_\gamma\}$, $\gamma\in(0,1)$: $D(P_{\bm{\mu},\sigma}\|\tilde{P}_0)\le\frac{1}{N}\sum_jD(U_j\|U_j^0)$. Hence members of the family with average per-sample divergence at most $\epsilon$ lie in $\mathcal{U}_\epsilon$, and $\max_{\bm{\mu},\sigma}H\le\sup_P\{\mathbb{E}_P[\ell]-\alpha D(P\|\tilde{P}_0)\}$.
\end{proposition}

\begin{proof}[Proof sketch]
Both distributions are mixtures with identical weights whose $j$-th components share the label factor $\delta_{y_j}$, so that $D(U_j\otimes\delta_{y_j}\|U_j^0\otimes\delta_{y_j})=D(U_j\|U_j^0)$; the claim follows from the joint convexity of $D_{\mathrm{KL}}$ and of $D_\gamma$ for $\gamma\in[0,1]$~\cite{vanerven2014renyi} and from $\mathbb{E}_{P_{\bm{\mu},\sigma}}[\ell]=\frac{1}{N}\sum_j\mathbb{E}_{U_j}[\ell]$, which gives $H\le\mathbb{E}_{P_{\bm{\mu},\sigma}}[\ell]-\alpha D(P_{\bm{\mu},\sigma}\|\tilde{P}_0)$.
\end{proof}

The inequality is in general strict, as overlapping mixture components reduce the divergence between the mixtures. The surrogate $H$ thus charges the adversary at least the true divergence, so the parametric objective never overstates the worst-case risk, and its per-sample form lets the means $\bm{\mu}_j$ be updated independently within a mini-batch. The restriction $\gamma\in(0,1)$ is needed because joint convexity of $D_\gamma$ is guaranteed only for orders in $[0,1]$~\cite{vanerven2014renyi}.

\begin{proposition}[Mean--variance form]
\label{prop:meanvar}
For fixed $\bm{\theta}$, let $m=\mathbb{E}_{\tilde{P}_0}[\ell]$ and $v=\operatorname{Var}_{\tilde{P}_0}[\ell]>0$. Then (i) $\sup_P\{\mathbb{E}_P[\ell]-\alpha D_{\mathrm{KL}}(P\|\tilde{P}_0)\}=\alpha\log\mathbb{E}_{\tilde{P}_0}[e^{\ell/\alpha}]=m+\frac{v}{2\alpha}+O(\alpha^{-2})$, attained by $dP^*/d\tilde{P}_0\propto e^{\ell/\alpha}$; and (ii) for $D=D_{\mathrm{KL}}$, $\sup_{P\in\mathcal{U}_\epsilon}\mathbb{E}_P[\ell]=m+\sqrt{2\epsilon v}+O(\epsilon)$ as $\epsilon\to0$.
\end{proposition}

\begin{proof}[Proof sketch]
(i) Let $Z=\mathbb{E}_{\tilde{P}_0}[e^{\ell/\alpha}]$, so that $dP^*/d\tilde{P}_0=e^{\ell/\alpha}/Z$. For every $P\ll\tilde{P}_0$, $\log(dP/d\tilde{P}_0)=\log(dP/dP^*)+\ell/\alpha-\log Z$, hence the objective equals $\alpha\log Z-\alpha D_{\mathrm{KL}}(P\|P^*)$, which is maximal at $P=P^*$; the expansion is the cumulant expansion $\log\mathbb{E}[e^{t\ell}]=tm+\frac{t^2}{2}v+O(t^3)$ at $t=1/\alpha$. (ii) The objective is linear in $P$ and $\tilde{P}_0$ is strictly feasible, so by Lagrangian duality the left side is $\inf_{\alpha>0}\Phi(\alpha)$ with $\Phi(\alpha)=\alpha\epsilon+\alpha\log\mathbb{E}_{\tilde{P}_0}[e^{\ell/\alpha}]$; inserting (i) and minimizing $\alpha\epsilon+\frac{v}{2\alpha}$ at $\alpha^*=\sqrt{v/(2\epsilon)}$ gives the value~\cite{gotoh2018robust,namkoong2017variance}.
\end{proof}

Proposition~\ref{prop:meanvar}(ii) is a guarantee under distribution shift: if the (smoothed) data distribution $Q$ of an unseen subject satisfies $D_{\mathrm{KL}}(Q\|\tilde{P}_0)\le\epsilon$, then $\mathbb{E}_Q[\ell]\le m+\sqrt{2\epsilon v}+O(\epsilon)$, so the robust objective controls the risk of every such subject through the mean loss and the loss variance $v$, a measure of the decoder's sensitivity to data variations. The statement is population-level relative to $\tilde{P}_0$; it does not cover the finite-sample error of estimating $\tilde{P}_0$, nor subjects outside the ball. For $\text{PMDV}_\alpha$, $D_\gamma\le D_{\mathrm{KL}}$ makes both values in Proposition~\ref{prop:meanvar} lower bounds on its worst-case risk. The minimizer $\alpha^*$ also links the penalized and constrained forms: to leading order, a fixed $\alpha$ corresponds to the radius $\epsilon=v/(2\alpha^2)$, so $\alpha$ acts as an inverse radius.

\begin{figure*}[t]
  \centering
  \begin{subfigure}[b]{0.3\textwidth}
    \centering
    \includegraphics[width=\linewidth]{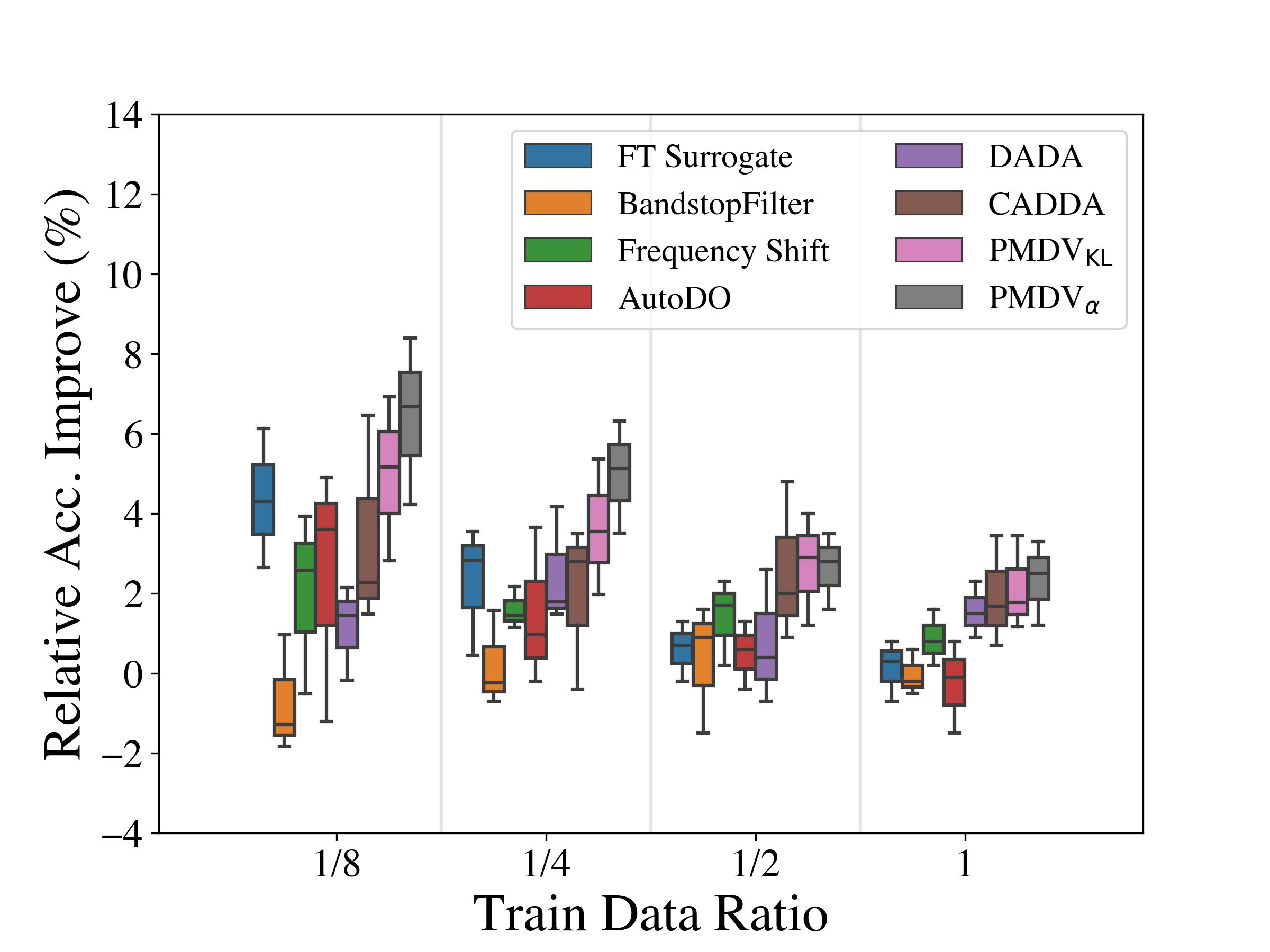}
    \caption{BCI IV-2a}
  \end{subfigure}\hspace{0.01\textwidth}
  \begin{subfigure}[b]{0.3\textwidth}
    \centering
    \includegraphics[width=\linewidth]{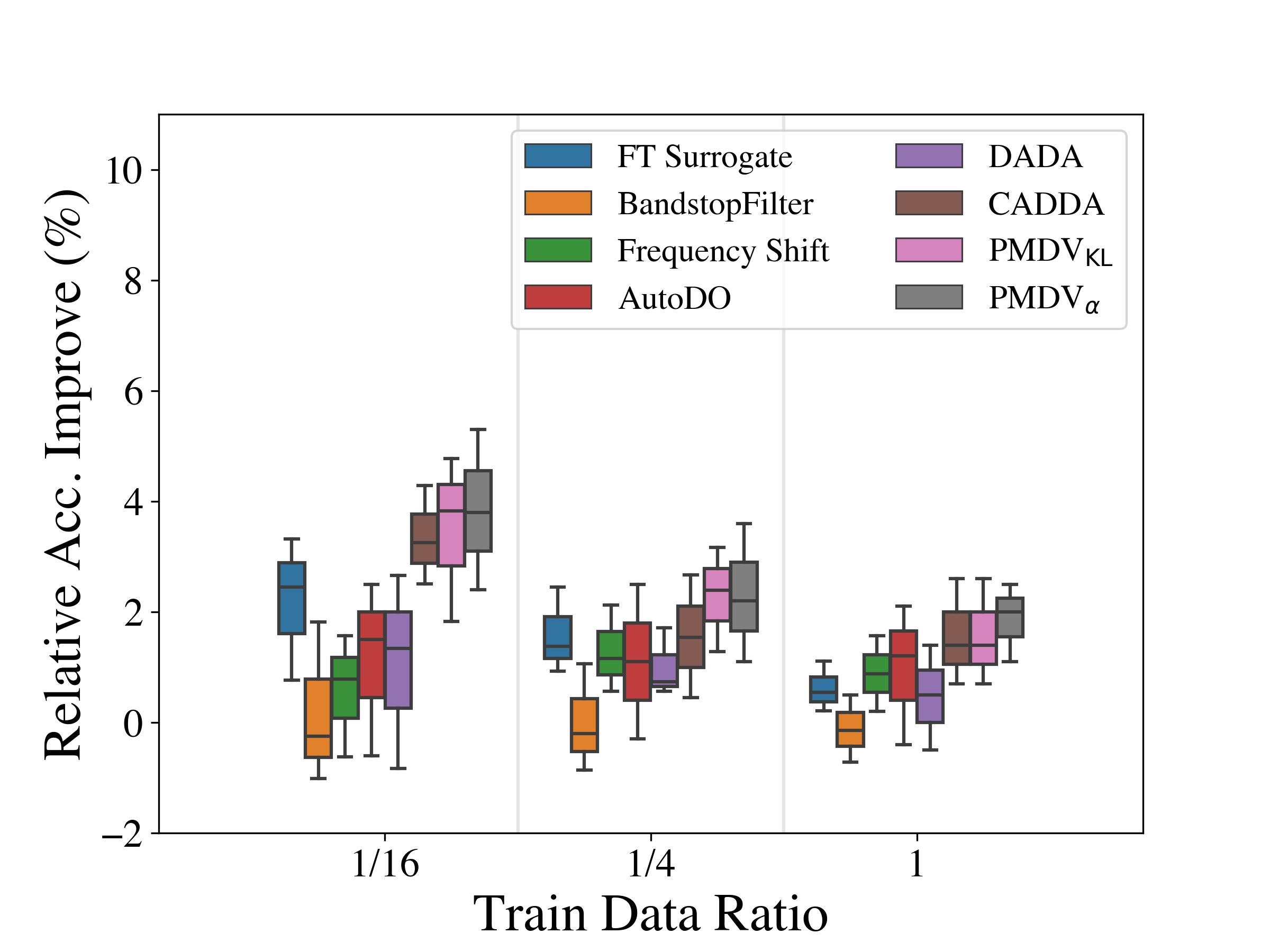}
    \caption{High Gamma}
  \end{subfigure}\hspace{0.01\textwidth}
  \begin{subfigure}[b]{0.3\textwidth}
    \centering
    \includegraphics[width=\linewidth]{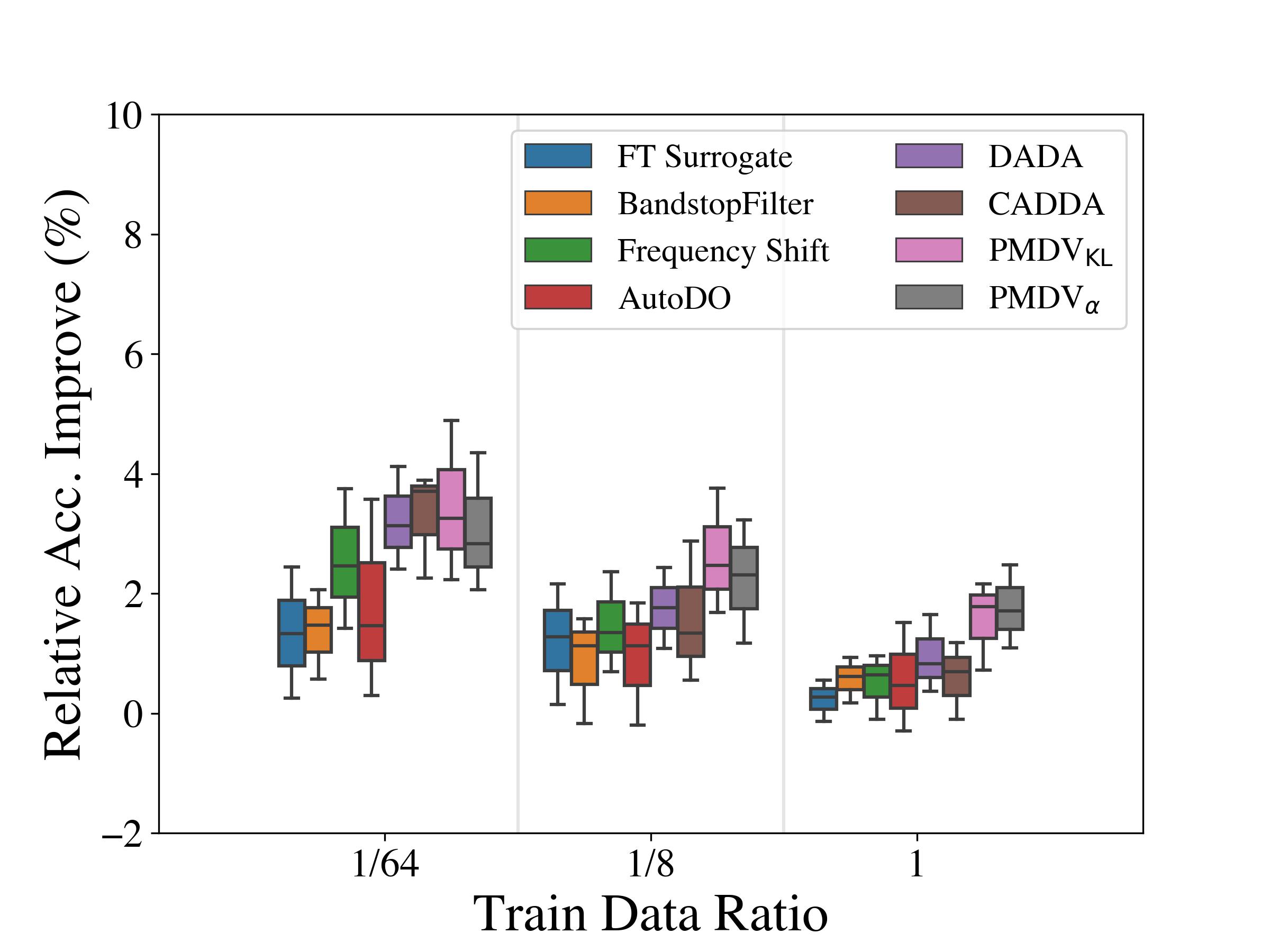}
    \caption{SEED}
  \end{subfigure}
  \caption{Accuracy change over the base model (percentage points) for different training-data ratios in cross-subject classification. (a) BCI IV-2a, (b) High Gamma, (c) SEED.}
  \label{fig:ratio}
\end{figure*}

\begin{table*}[t]
  \caption{Cross-subject results in \%: accuracy (Acc.), ROC-AUC (AUC) and mean corruption error (CE, Sec.~\ref{sec:robust}); mean$\pm$std over 10 runs.}
  \label{tab:main}
  \footnotesize
  \begin{tabular}{l|ccc|ccc|ccc}
    \toprule
     & \multicolumn{3}{c|}{BCI IV-2a} & \multicolumn{3}{c|}{High Gamma} & \multicolumn{3}{c}{SEED} \\
    Method & Acc.$\uparrow$ & AUC$\uparrow$ & CE$\downarrow$ & Acc.$\uparrow$ & AUC$\uparrow$ & CE$\downarrow$ & Acc.$\uparrow$ & AUC$\uparrow$ & CE$\downarrow$ \\
    \midrule
    FT Surrogate    & \ms{51.85}{0.96} & \ms{69.31}{0.58} & \ms{60.76}{2.08} & \ms{76.64}{0.45} & \ms{84.61}{0.32} & \ms{48.54}{1.61} & \ms{67.18}{0.37} & \ms{75.40}{0.65} & \ms{54.53}{1.39} \\
    BandStopFilter  & \ms{51.63}{0.52} & \ms{68.67}{0.81} & \ms{65.37}{3.45} & \ms{75.89}{0.37} & \ms{84.19}{0.83} & \ms{50.76}{2.28} & \ms{66.75}{0.43} & \ms{75.24}{0.26} & \ms{56.14}{1.60} \\
    Frequency Shift & \ms{52.90}{0.74} & \ms{70.04}{0.39} & \ms{63.10}{1.24} & \ms{77.05}{0.61} & \ms{85.37}{0.45} & \ms{47.69}{2.13} & \ms{67.92}{0.88} & \ms{74.95}{0.31} & \ms{51.96}{1.91} \\
    AutoDO          & \ms{51.07}{1.23} & \ms{68.29}{1.16} & \ms{58.53}{0.92} & \ms{76.33}{0.84} & \ms{83.52}{1.59} & \ms{44.61}{2.12} & \ms{66.54}{1.06} & \ms{75.13}{0.70} & \ms{54.27}{0.63} \\
    DADA            & \ms{53.58}{0.37} & \ms{70.80}{0.63} & \ms{58.25}{1.96} & \ms{76.47}{1.32} & \ms{84.40}{0.74} & \ms{42.52}{3.35} & \ms{68.26}{0.62} & \ms{76.39}{0.44} & \ms{53.44}{2.67} \\
    CADDA           & \ms{53.92}{1.95} & \ms{71.25}{1.27} & \ms{56.64}{1.33} & \ms{77.73}{1.10} & \ms{86.18}{1.26} & \ms{42.07}{1.58} & \ms{67.98}{0.53} & \ms{75.61}{0.86} & \ms{51.81}{1.86} \\
    \midrule
    SAM             & \ms{53.27}{0.95} & \ms{70.96}{0.94} & \ms{57.60}{1.41} & \ms{76.92}{0.98} & \ms{85.94}{1.13} & \ms{41.18}{1.35} & \ms{68.06}{0.93} & \ms{75.87}{1.14} & \ms{52.30}{1.78} \\
    DRO-WGF         & \ms{53.65}{1.18} & \ms{71.13}{0.76} & \ms{57.39}{0.88} & \ms{77.21}{0.86} & \ms{86.29}{0.65} & \ms{40.47}{1.01} & \ms{68.49}{1.32} & \ms{76.18}{0.96} & \ms{51.75}{1.21} \\
    \midrule
    $\text{PMDV}_{\mathrm{KL}}$ & \ms{54.41}{1.33} & \ms{71.91}{0.42} & \ms{53.82}{2.61} & \ms{78.56}{0.74} & \ms{86.82}{0.95} & \ms{38.74}{1.95} & \ms{69.74}{1.49} & \ms{77.25}{0.87} & \ms{49.46}{1.54} \\
    $\text{PMDV}_\alpha$   & \ms{55.04}{0.62} & \ms{72.38}{1.45} & \ms{53.08}{1.70} & \ms{78.33}{1.82} & \ms{87.27}{1.29} & \ms{38.39}{1.47} & \ms{69.82}{1.10} & \ms{77.41}{0.74} & \ms{48.11}{1.02} \\
    \bottomrule
  \end{tabular}
\end{table*}

\begin{table*}[t]
  \caption{Accuracy (\%) under white-box attacks: PGD $\ell_\infty$ with radius 0.02 and 0.1 on the normalized EEG segments, and C\&W $\ell_2$ (settings in Sec.~\ref{sec:robust}). Chance level is 25\% for BCI IV-2a and High Gamma and 33.3\% for SEED.}
  \label{tab:adv}
  \footnotesize
  \begin{tabular}{l|ccc|ccc|ccc}
    \toprule
    Dataset & \multicolumn{3}{c|}{BCI IV-2a} & \multicolumn{3}{c|}{High Gamma} & \multicolumn{3}{c}{SEED} \\
    Method & PGD (0.02) & PGD (0.1) & C\&W & PGD (0.02) & PGD (0.1) & C\&W & PGD (0.02) & PGD (0.1) & C\&W \\
    \midrule
    AutoDO   & \ms{27.93}{0.65} & \ms{2.10}{0.57} & \ms{12.46}{2.59} & \ms{42.51}{0.82} & \ms{1.84}{0.49} & \ms{36.45}{1.60} & \ms{16.73}{1.01} & \ms{4.55}{0.59} & \ms{8.26}{1.74} \\
    DADA     & \ms{23.57}{2.41} & \ms{1.49}{0.28} & \ms{16.10}{1.63} & \ms{33.28}{1.74} & \ms{3.20}{0.33} & \ms{38.69}{3.12} & \ms{15.95}{1.47} & \ms{1.94}{0.65} & \ms{5.02}{0.43} \\
    CADDA    & \ms{31.38}{1.12} & \ms{1.74}{0.15} & \ms{16.92}{1.44} & \ms{37.69}{3.03} & \ms{2.52}{0.20} & \ms{34.85}{2.76} & \ms{15.09}{3.26} & \ms{2.41}{0.33} & \ms{9.18}{0.85} \\
    \midrule
    SAM      & \ms{34.75}{0.87} & \ms{2.54}{0.48} & \ms{15.61}{1.20} & \ms{45.65}{2.19} & \ms{2.81}{0.57} & \ms{40.51}{2.14} & \ms{17.83}{1.74} & \ms{3.44}{0.52} & \ms{8.80}{1.22} \\
    DRO-WGF  & \ms{40.23}{0.90} & \ms{3.82}{0.61} & \ms{16.74}{1.37} & \ms{51.48}{1.76} & \ms{4.95}{0.52} & \ms{42.04}{1.38} & \ms{18.17}{2.05} & \ms{6.23}{0.97} & \ms{10.25}{0.92} \\
    \midrule
    $\text{PMDV}_{\mathrm{KL}}$ & \ms{42.81}{1.29} & \ms{4.56}{0.40} & \ms{18.03}{2.16} & \ms{56.94}{2.51} & \ms{5.47}{0.85} & \ms{44.18}{1.93} & \ms{19.60}{1.82} & \ms{8.78}{0.81} & \ms{11.93}{1.67} \\
    $\text{PMDV}_\alpha$ & \ms{42.20}{0.94} & \ms{4.15}{0.23} & \ms{20.57}{0.69} & \ms{58.15}{1.41} & \ms{5.86}{1.19} & \ms{50.91}{0.80} & \ms{18.84}{2.29} & \ms{7.30}{0.46} & \ms{12.12}{0.76} \\
    \bottomrule
  \end{tabular}
\end{table*}

\begin{proposition}[Exactness to second order]
\label{prop:exact}
Fix $\bm{\theta}$ and sample $j$, and let $\ell(\bm{\theta};\bm{x}_j+\bm{u},y_j)=\ell_j+\bm{a}_j^\top\bm{u}+\frac{1}{2}\bm{u}^\top\operatorname{diag}(\bm{h}_j)\bm{u}$ with $\bm{h}_j<\alpha\rho^{-2}$. Then the per-sample KL worst case $dU_j^*/dU_j^0\propto e^{\ell/\alpha}$ is the Gaussian with mean $\bm{x}_j+\bm{a}_j\oslash(\alpha\rho^{-2}-\bm{h}_j)$ and precision $\rho^{-2}-\bm{h}_j/\alpha$; it is the fixed point of Eqs.~\ref{eq:mu}--\ref{eq:prec} with exact curvature, and its value is $m_j+\frac{v_j}{2\alpha}+O(\alpha^{-2})$ with $m_j=\mathbb{E}_{U_j^0}[\ell]$ and $v_j=\operatorname{Var}_{U_j^0}[\ell]=\sum_k\rho_k^2a_{jk}^2+\frac{1}{2}\sum_k\rho_k^4h_{jk}^2$.
\end{proposition}

\begin{proof}[Proof sketch]
Tilting the density of $U_j^0$ by $e^{\ell/\alpha}$ and completing the square in each coordinate gives the stated Gaussian. With $\bm{g}_j=\bm{a}_j+\bm{h}_j\odot\bm{\delta}_j$, Eq.~\ref{eq:mu} is stationary iff $\bm{\delta}_j=\bm{a}_j\oslash(\alpha\rho^{-2}-\bm{h}_j)$, and Eq.~\ref{eq:prec} with $\hat{\bm{h}}=\bm{h}_j$ iff $\sigma^{-2}=\rho^{-2}-\bm{h}_j/\alpha$. The Gaussian integral gives the value in closed form,
\[
  \alpha\log\mathbb{E}_{U_j^0}[e^{\ell/\alpha}]=\ell_j+\textstyle\sum_k\Big[\frac{\rho_k^2a_{jk}^2}{2(\alpha-\rho_k^2h_{jk})}-\frac{\alpha}{2}\log\Big(1-\frac{\rho_k^2h_{jk}}{\alpha}\Big)\Big],
\]
whose expansion in $1/\alpha$ yields $m_j=\ell_j+\frac{1}{2}\sum_k\rho_k^2h_{jk}$ and $v_j$, in agreement with Proposition~\ref{prop:meanvar}(i) and the variance of a Gaussian quadratic form.
\end{proof}

Under a local quadratic model the Gaussian restriction thus loses nothing for the per-sample objective: the inner loop moves towards the exact worst case (with a shared covariance, towards precision $\rho^{-2}-\bar{\bm{h}}/\alpha$ for the batch-averaged curvature $\bar{\bm{h}}$), and minimizing over $\bm{\theta}$ penalizes the decoder's input-gradient energy $\sum_k\rho_k^2a_{jk}^2$ and input curvature $\sum_k\rho_k^4h_{jk}^2$, i.e., its sensitivity to each channel--time entry weighted by the nominal noise level. The condition $\bm{h}_j<\alpha\rho^{-2}$, under which the penalty dominates the curvature, is also what gives Eq.~\ref{eq:prec} a positive fixed point; Eq.~\ref{eq:pos} keeps the iterates positive in every case. The decomposition also shows what the worst case adds to Gaussian noise augmentation, which minimizes $m_j$ alone: $m_j$ does not depend on $\bm{a}_j$, since the linear term has zero mean under $U_j^0$, so the input-gradient penalty $\sum_k\rho_k^2a_{jk}^2/(2\alpha)$ is specific to PMDV. As $\alpha\to\infty$, the shift vanishes and the precision returns to $\rho^{-2}$, recovering Gaussian noise augmentation, whereas a smaller $\alpha$ admits larger shifts and a stronger gradient penalty.

\begin{figure*}[t]
  \centering
  \begin{subfigure}[b]{0.16\textwidth}
    \includegraphics[width=\linewidth]{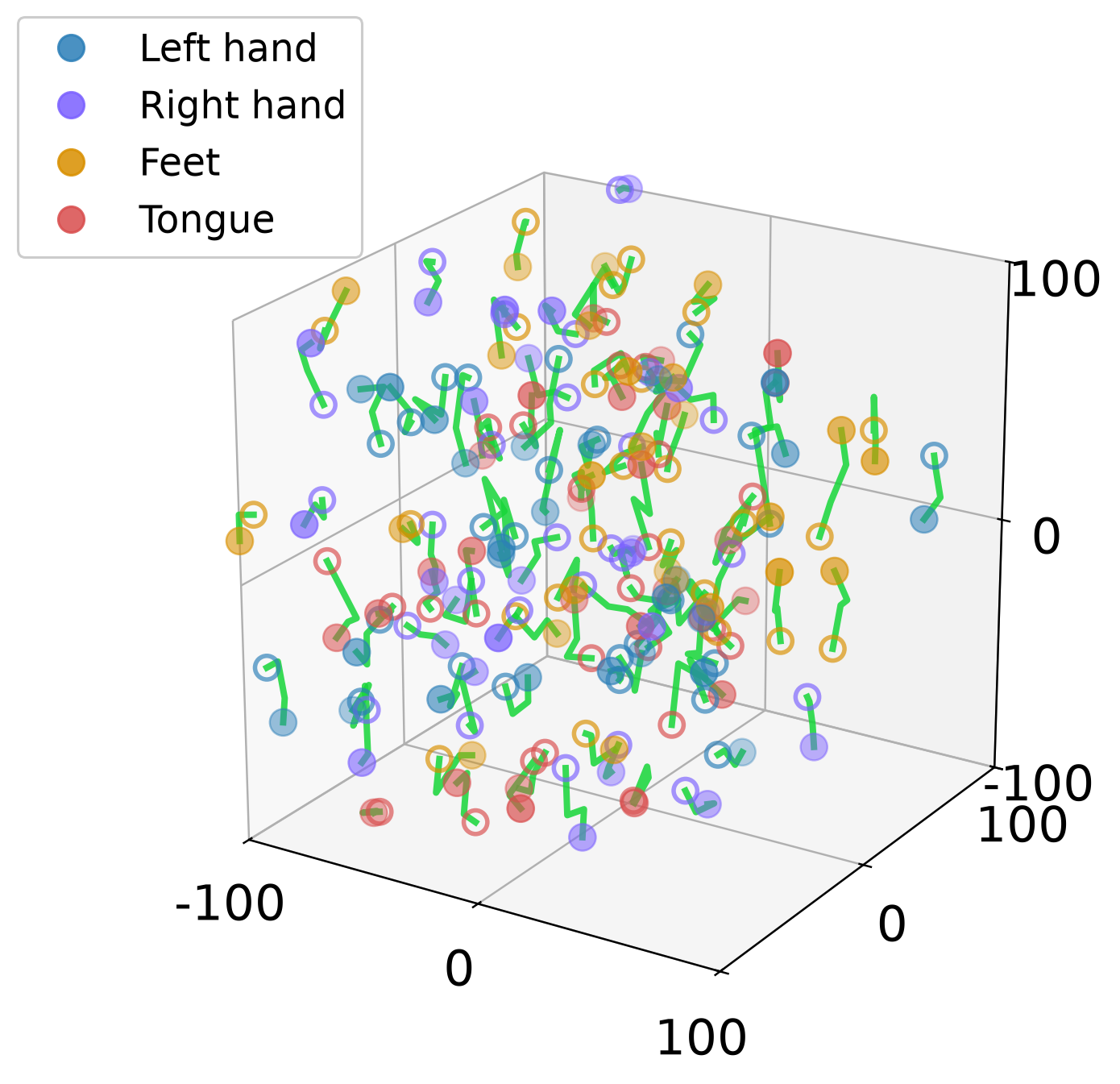}
    \caption{3 steps}
  \end{subfigure}\hfill
  \begin{subfigure}[b]{0.16\textwidth}
    \includegraphics[width=\linewidth]{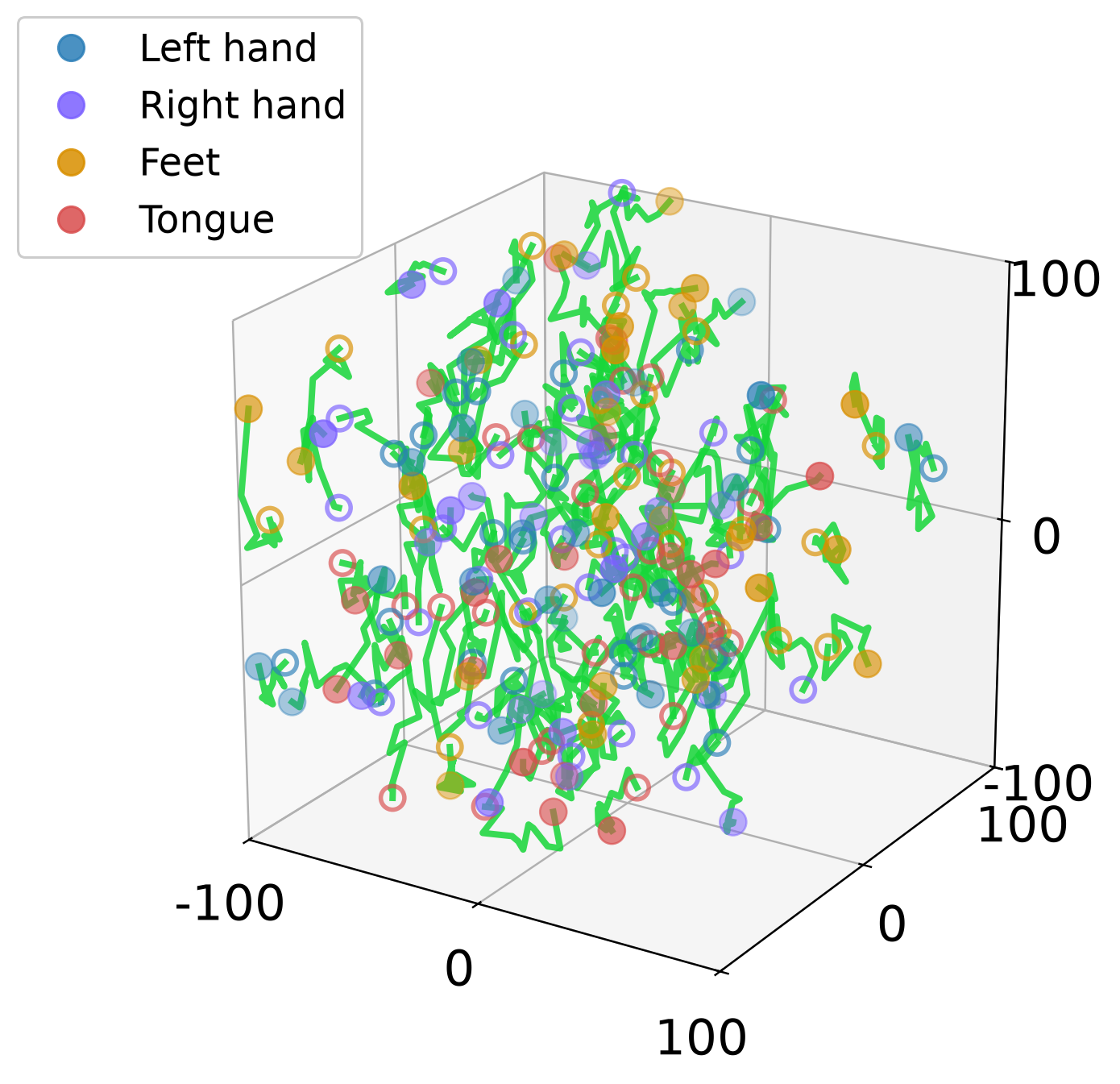}
    \caption{10 steps}
  \end{subfigure}\hfill
  \begin{subfigure}[b]{0.16\textwidth}
    \includegraphics[width=\linewidth]{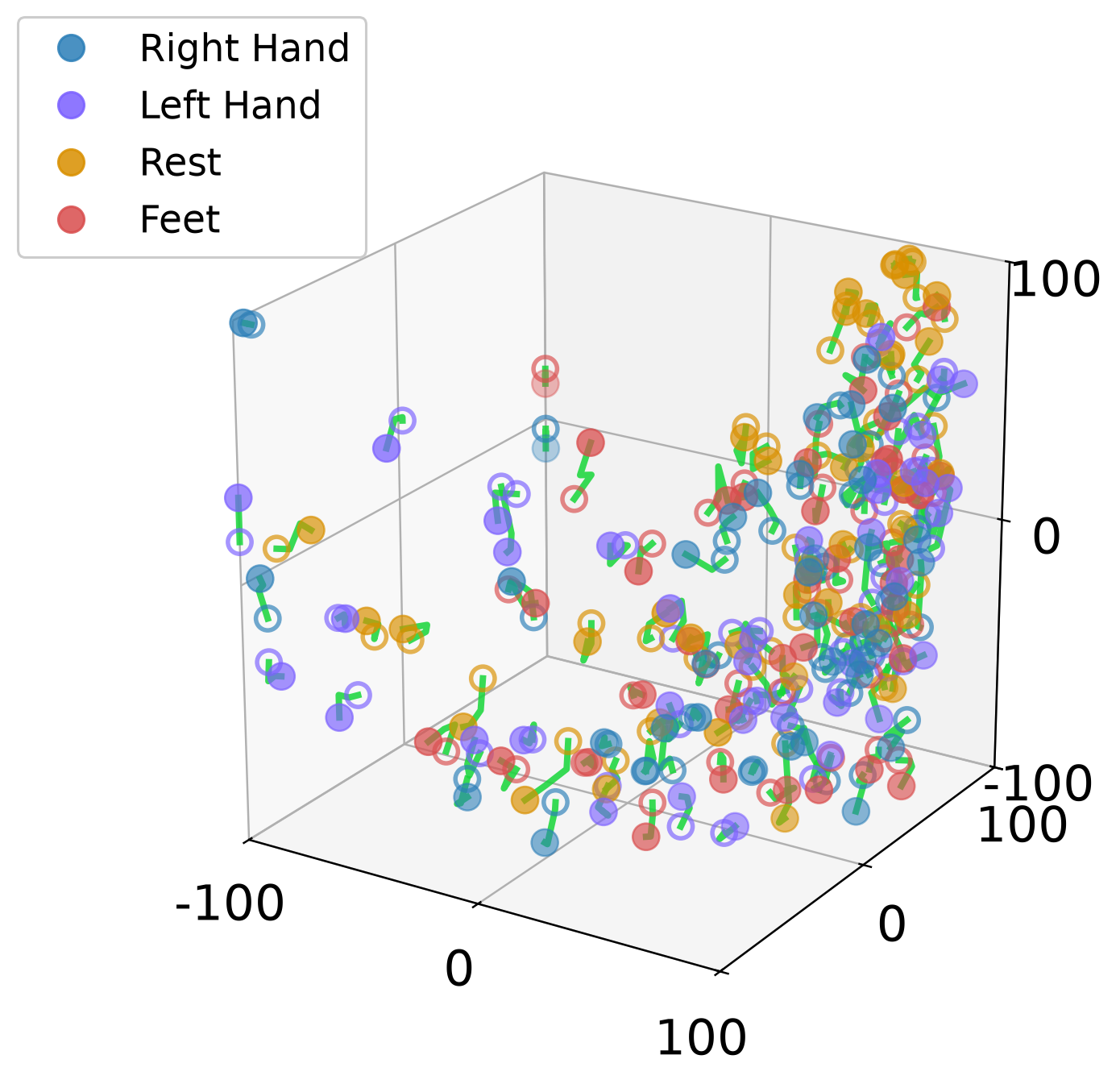}
    \caption{3 steps}
  \end{subfigure}\hfill
  \begin{subfigure}[b]{0.16\textwidth}
    \includegraphics[width=\linewidth]{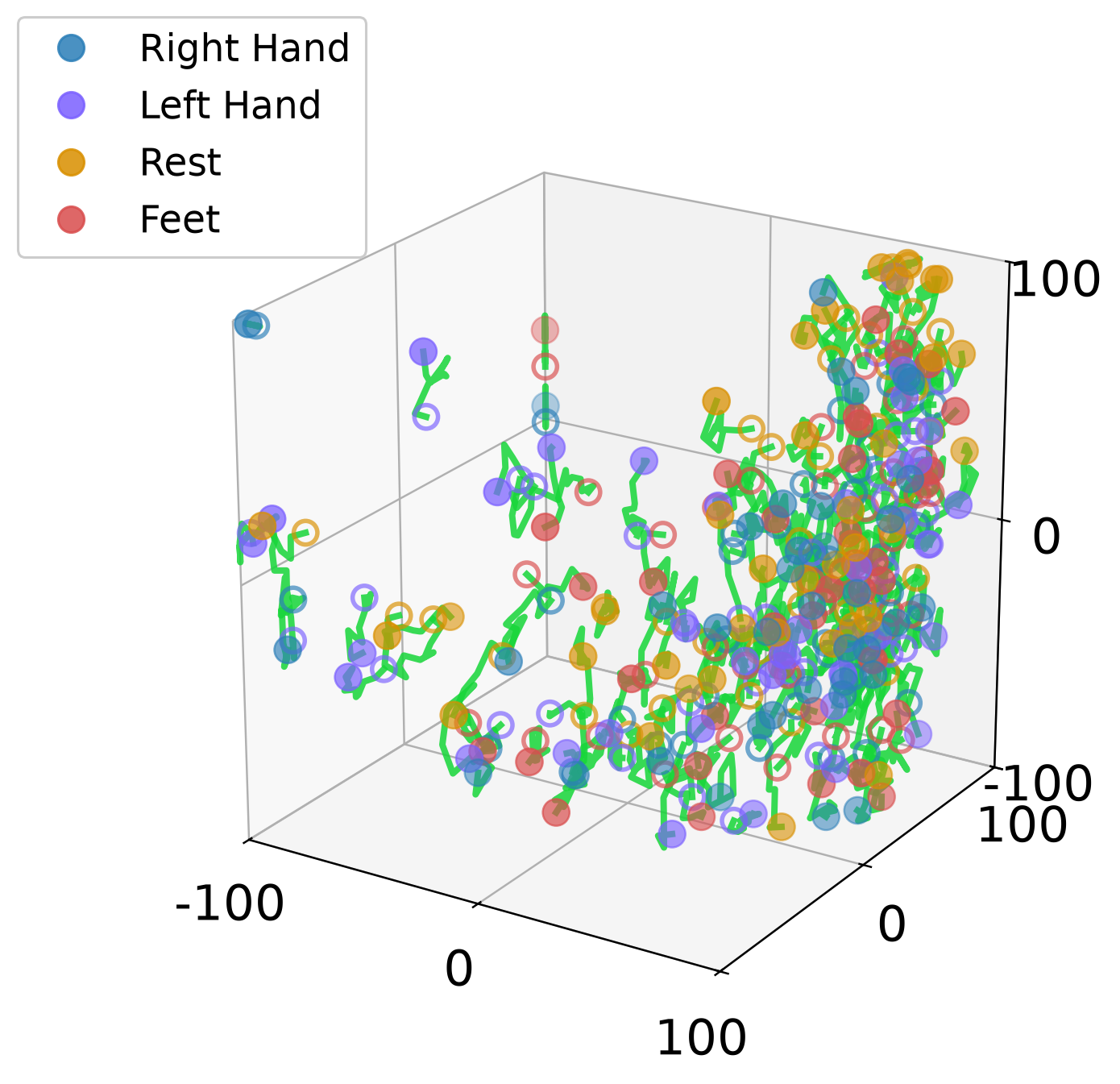}
    \caption{10 steps}
  \end{subfigure}\hfill
  \begin{subfigure}[b]{0.16\textwidth}
    \includegraphics[width=\linewidth]{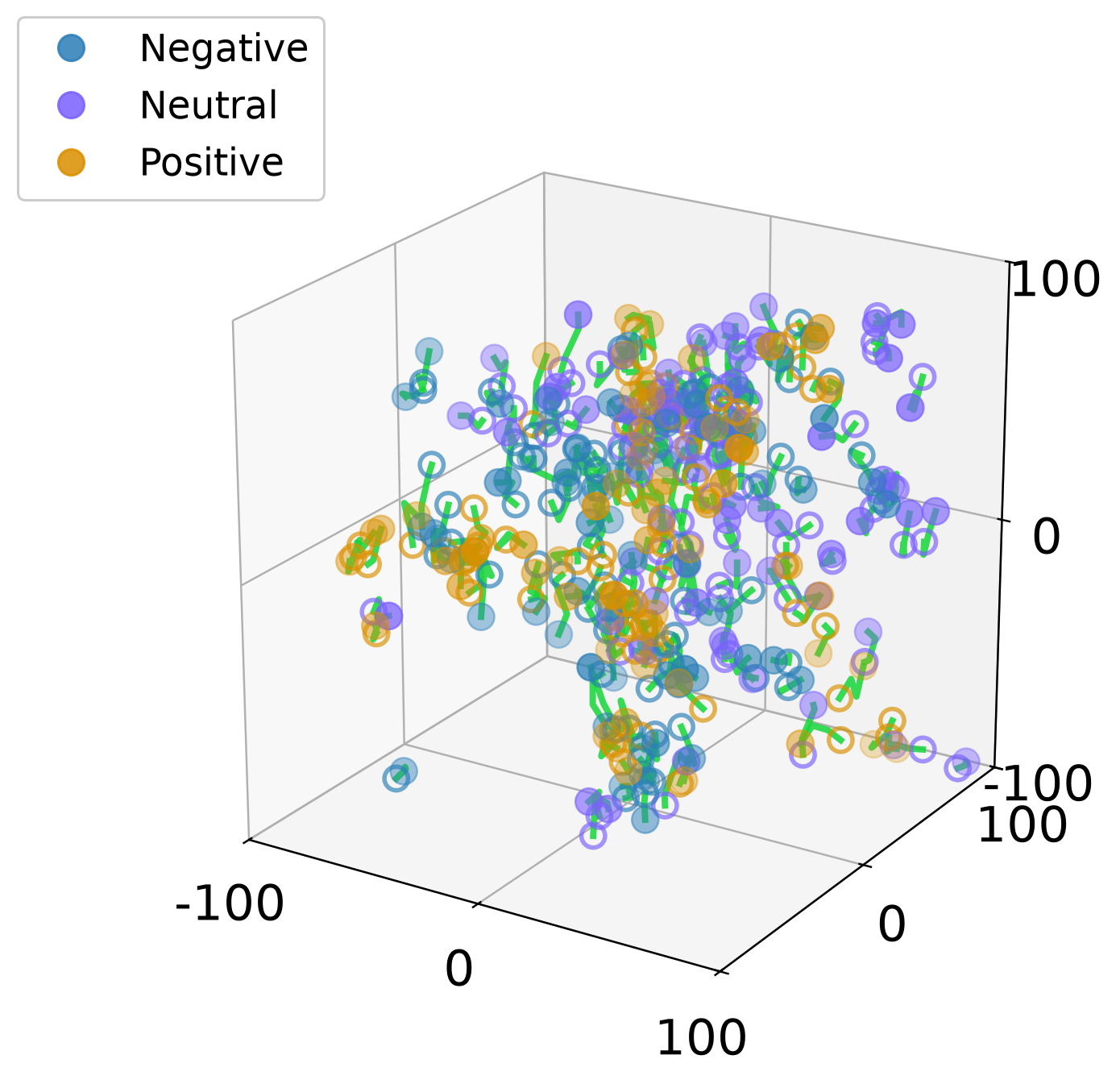}
    \caption{3 steps}
  \end{subfigure}\hfill
  \begin{subfigure}[b]{0.16\textwidth}
    \includegraphics[width=\linewidth]{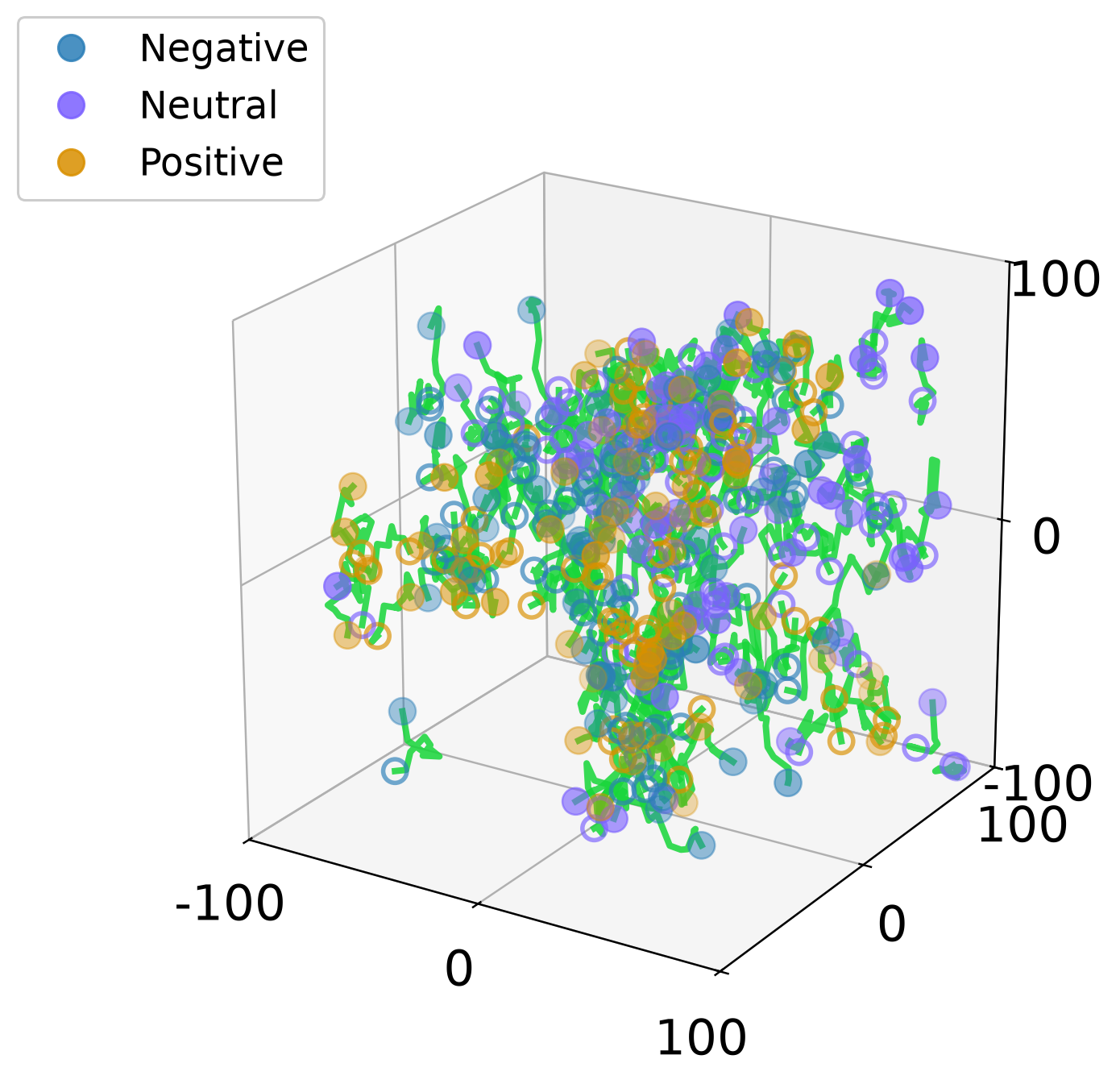}
    \caption{10 steps}
  \end{subfigure}
  \caption{t-SNE visualization of decoder features along the evolution trajectories of the per-sample means after 3 and 10 distribution updates, for BCI IV-2a (a, b), high gamma (c, d) and SEED (e, f).}
  \label{fig:tsne}
\end{figure*}

\begin{figure}[htbp]
  \centering
  \begin{subfigure}[b]{0.48\linewidth}
    \includegraphics[width=\linewidth]{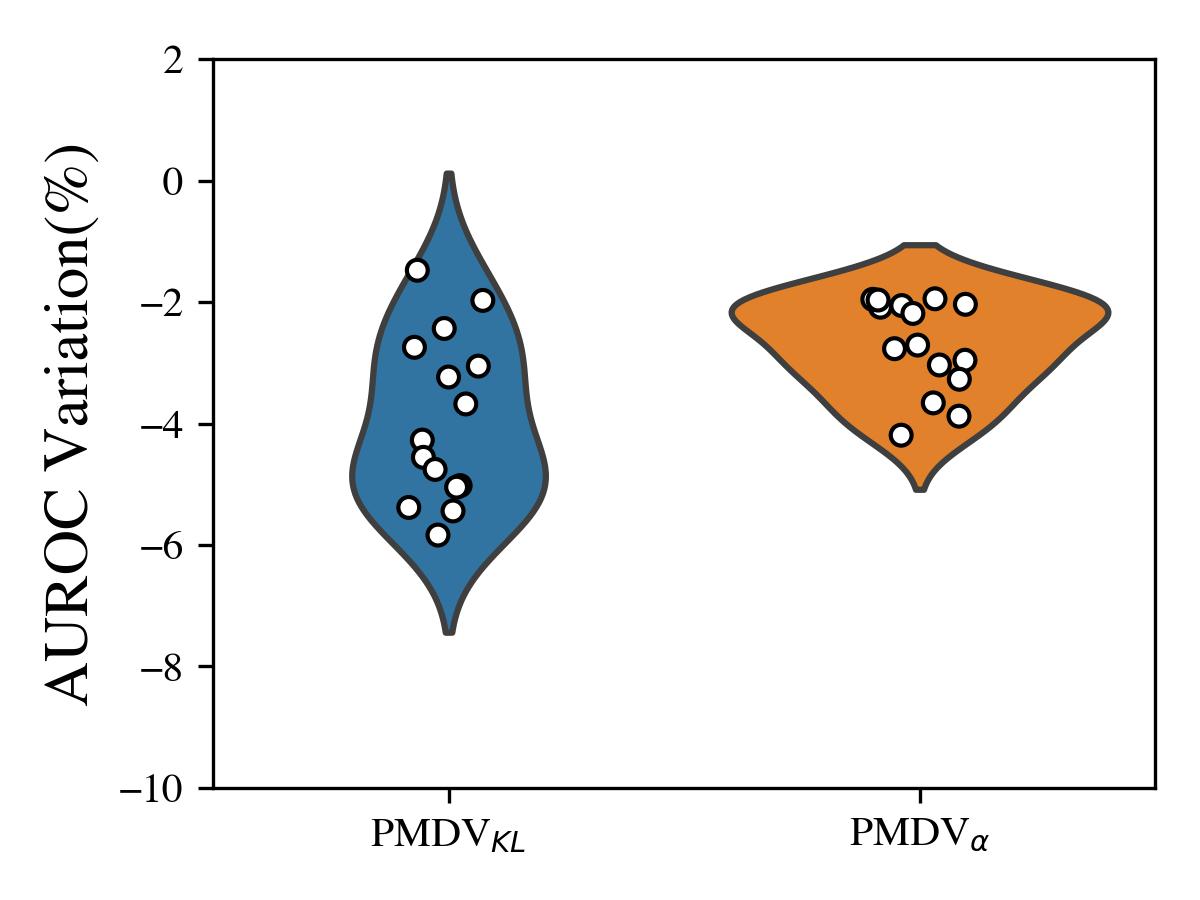}
    \caption{}\label{fig:corruption_auroc}
  \end{subfigure}\hfill
  \begin{subfigure}[b]{0.48\linewidth}
    \includegraphics[width=\linewidth]{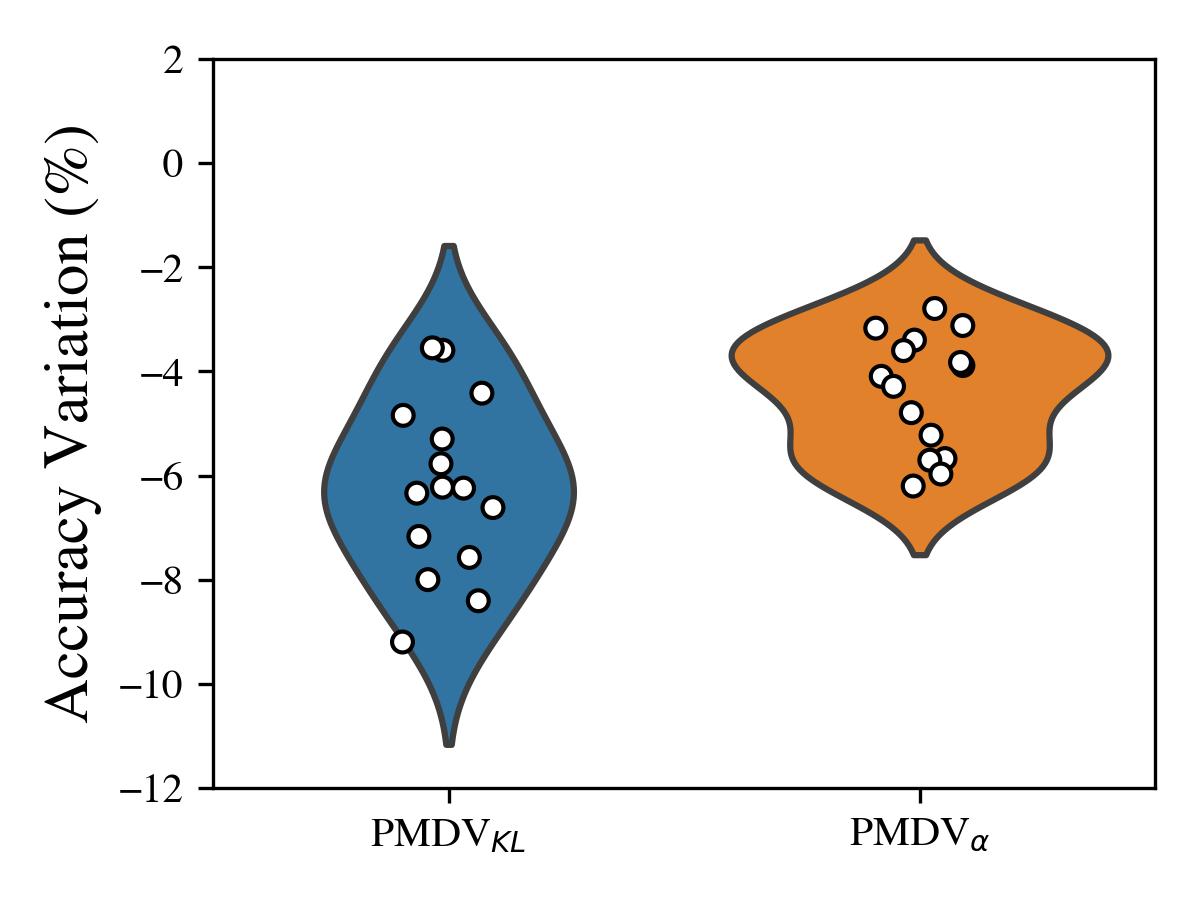}
    \caption{}\label{fig:corruption_acc}
  \end{subfigure}
  \caption{Comparison on the deterioration of AUROC and accuracy for cross-subject setting of BCI IV-2a dataset when we perform different types of corruption operations with varying corruption intensity on the data embeddings.}
  \label{fig:corruption}
\end{figure}

\section{Experiments}
%% ===========================================================================

We evaluate PMDV in cross-subject decoding, where all data of the test subject are held out, and assess robustness to signal corruptions and adversarial perturbations, the contribution of each component, hyperparameter sensitivity and computational cost.

\subsection{Experimental Setup}
\label{sec:setup}

\paragraph{Datasets and Data Processing.} We use three publicly available EEG datasets: BCI IV-2a~\cite{tangermann2012review} \footnote{\url{http://bnci-horizon-2020.eu/database/data-sets}}, the high gamma dataset~\cite{schirrmeister2017deep} \footnote{\url{https://github.com/robintibor/high-gamma-dataset}} and SEED~\cite{duan2013differential} \footnote{\url{http://bcmi.sjtu.edu.cn/~seed/downloads.html}}, which cover motor imagery classification and emotion recognition. BCI IV-2a contains recordings from nine subjects performing four-class motor imagery (left hand, right hand, feet and tongue), acquired with 22 channels at 250\,Hz; we use both sessions ($2{\times}288$ trials) of each subject. The interval from $t=3$\,s to $t=6$\,s relative to trial onset (the cue appears at $t=2$\,s) is segmented into overlapping windows of size $400\times22$ (time steps $\times$ channels) with a stride of 50. The high gamma dataset contains 14 subjects with 880 trials each over four classes (left hand, right hand, feet and rest). We retain the 44 channels over the motor cortex, resample to 250\,Hz, and segment each trial into windows of size $400\times44$ with a stride of 100. SEED contains recordings from 15 subjects watching film clips that elicit positive, neutral or negative emotions, acquired with a 62-channel ESI NeuroScan system and down-sampled to 200\,Hz; we use the first session (15 trials) per subject and segment each trial into windows of size $800\times62$ with a stride of 100. All signals are band-pass filtered to 4--38\,Hz (BCI IV-2a and high gamma) or 1--75\,Hz (SEED) and normalized by per-channel z-scoring with the mean and standard deviation estimated on the training subjects of each fold; the adversarial budgets below refer to this normalized scale. Accuracy and ROC-AUC (macro-averaged one-vs-rest) are computed at the window level.

\subsection{Cross-subject Performance}
\label{sec:cross}

Table~\ref{tab:main} summarizes cross-subject decoding. Relative to the strongest baseline, $\text{PMDV}_{\mathrm{KL}}$ changes accuracy by $+0.49$, $+0.83$ and $+1.25$ percentage points on BCI IV-2a, high gamma and SEED, and $\text{PMDV}_\alpha$ by $+1.12$, $+0.60$ and $+1.33$. Relative to Gaussian noise augmentation, which shares PMDV's reference distribution, the changes are $+1.26$, $+0.20$ and $+1.26$ points for $\text{PMDV}_{\mathrm{KL}}$ and $+1.89$, $-0.03$ and $+1.34$ for $\text{PMDV}_\alpha$.

Fig.~\ref{fig:ratio} reports the accuracy change over the base model for training-data fractions in $[1/8,1]$ for BCI IV-2a, $[1/16,1]$ for high gamma and $[1/64,1]$ for SEED.

\paragraph{Evaluation Protocol.} We follow a leave-one-subject-out protocol: in each fold one subject is held out for testing and the remaining subjects form the training set. Within each fold, two training subjects are further held out as validation subjects for selecting the hyperparameters and the number of training epochs of every method, so the test subject is never used for model selection. Results are averaged over test subjects and reported as mean$\pm$std over 10 independent runs.

\paragraph{Baselines.} We compare with three groups of baselines: 1) \textbf{Domain-specific augmentations} apply transformations inspired by neurophysiology in the time, spatial, or frequency domains, including \textbf{FT surrogate}~\cite{schwabedal2018addressing}, which randomizes Fourier phases while preserving power spectra; \textbf{BandstopFilter}~\cite{mohsenvand2020contrastive}, which removes narrow random frequency bands; and \textbf{Frequency shift}~\cite{freer2020data}, which applies a sampled global frequency offset. 2) \textbf{Gradient-based automatic data augmentations} optimize policies end-to-end, including \textbf{DADA}~\cite{li2020dada}, \textbf{CADDA}~\cite{rommel2022cadda}, and \textbf{AutoDO}~\cite{gudovskiy2021autodo}, which respectively relax policy search, incorporate class-aware policy selection, and minimize train-test distribution discrepancy through implicit differentiation. The learned policies are applied to the signal segments during retraining. 3) \textbf{Robust training} methods: \textbf{Gaussian noise} augmentation with the same noise level $\rho^2$ as PMDV, which equals PMDV with $\eta=0$ and therefore isolates the effect of learning the worst-case distribution; sharpness-aware minimization (\textbf{SAM})~\cite{foret2021sharpness}; and \textbf{DRO-WGF}~\cite{duan2023distributionally}, which evolves the training data with Wasserstein gradient flows for distributionally robust cross-subject EEG decoding.

\paragraph{Model and Training.} The base decoder is a compact architecture inspired by EEGNet~\cite{lawhern2018eegnet} with three convolutional layers applied to the $T\times C$ input. The first layer is a spatial convolution with kernels of size $(1,C)$, which mixes all $C$ channels at each time step; the second applies depthwise convolution with kernel size $(32,2)$ to extract temporal features; and the third consists of lightweight pointwise convolutions. Zero-padding preserves the spatial-temporal dimensions. All methods share this decoder and are trained with Adam (learning rate $\beta=10^{-3}$, batch size $B=64$) for at most 100 epochs, with early stopping on the validation subjects. For PMDV we use $K=6$ distribution updates per mini-batch, $\eta=10^{-3}$, $10^{-3}$, $10^{-4}$ and $\alpha=1.0$, $0.1$, $0.5$ for BCI IV-2a, high gamma and SEED respectively, selected on the validation subjects (Table~\ref{tab:sens}); $\rho$ and $\gamma$ are given in Sec.~\ref{sec:ngd}.

\subsection{Robustness to Corruptions and Adversarial Attacks}
\label{sec:robust}

\paragraph{Signal Corruptions.} The corruption error is the classification error averaged over four corruption types applied to the input signal (Gaussian noise, impulse noise, elastic transformations and randomized affine operations), each at five severity levels (for severity $s\in\{1,\dots,5\}$: Gaussian noise with standard deviation $0.1s$; impulse noise setting a fraction $0.01s$ of the entries to $\pm3$; elastic time warping with maximum displacement of $4s$ samples; and per-channel affine maps $x\mapsto ax+b$ with $a\sim\mathcal{U}[1-0.1s,\,1+0.1s]$ and $b\sim\mathcal{U}[-0.1s,\,0.1s]$). Averaged over the three datasets, $\text{PMDV}_{\mathrm{KL}}$ and $\text{PMDV}_\alpha$ reach a corruption error of 47.34\% and 46.53\%, compared with 49.87\% for the strongest baseline.

\begin{table}[t]
  \caption{Ablation of PMDV components: test accuracy (\%), mean$\pm$std over 10 runs.}
  \label{tab:ablation}
  \scriptsize
  \begin{tabular}{l|ccc}
    \toprule
    Variant & BCI IV-2a & High Gamma & SEED \\
    \midrule
    Shifts only ($\sigma^2=\rho^2$ fixed)        & \ms{53.89}{1.03} & \ms{78.17}{0.95} & \ms{69.20}{1.28} \\
    Variances only ($\bm{\mu}_j=\bm{x}_j$ fixed) & \ms{53.41}{1.54} & \ms{77.83}{1.26} & \ms{69.09}{0.87} \\
    Plain precision update (Eq.~\ref{eq:prec})   & \ms{54.12}{0.80} & \ms{78.14}{0.98} & \ms{69.45}{0.84} \\
    \midrule
    $\text{PMDV}_{\mathrm{KL}}$ (full) & \ms{54.41}{1.33} & \ms{78.56}{0.74} & \ms{69.74}{1.49} \\
    $\text{PMDV}_\alpha$ (full)        & \ms{55.04}{0.62} & \ms{78.33}{1.82} & \ms{69.82}{1.10} \\
    \bottomrule
  \end{tabular}
\end{table}

\begin{table}[t]
  \caption{Test accuracy (\%) when varying $\eta$, $\alpha$ or $K$ one at a time, with the others at their selected values; $\eta=0$ is Gaussian noise augmentation.}
  \label{tab:sens}
  \scriptsize
  \setlength{\tabcolsep}{3pt}
  \begin{tabular}{l|ccccc}
    \toprule
    $\eta$ ($\text{PMDV}_{\mathrm{KL}}$) & 0 & 1e-4 & 1e-3 & 5e-3 & \\
    \midrule
    BCI IV-2a  & \ms{53.15}{2.31} & \ms{53.44}{1.29} & \ms{54.41}{1.33} & \ms{53.38}{2.06} & \\
    High Gamma & \ms{78.36}{1.53} & \ms{78.92}{0.87} & \ms{78.56}{0.74} & \ms{78.70}{1.29} & \\
    SEED       & \ms{68.48}{1.27} & \ms{69.74}{1.49} & \ms{69.16}{3.03} & \ms{68.92}{2.11} & \\
    \midrule
    $\alpha$ ($\text{PMDV}_{\mathrm{KL}}$) & 0.05 & 0.1 & 0.5 & 1.0 & \\
    \midrule
    BCI IV-2a  & \ms{52.73}{0.92} & \ms{53.05}{1.39} & \ms{53.34}{2.03} & \ms{54.41}{1.33} & \\
    High Gamma & \ms{79.01}{2.83} & \ms{78.56}{0.74} & \ms{78.95}{0.72} & \ms{78.24}{1.35} & \\
    SEED       & \ms{69.45}{1.64} & \ms{69.82}{2.46} & \ms{69.74}{1.49} & \ms{69.61}{0.89} & \\
    \midrule
    $K$ & 2 & 4 & 6 & 8 & 10 \\
    \midrule
    BCI IV-2a, KL       & \ms{52.25}{1.18} & \ms{53.51}{1.62} & \ms{54.41}{1.33} & \ms{53.43}{1.31} & \ms{53.22}{1.25} \\
    BCI IV-2a, $\alpha$ & \ms{52.63}{0.84} & \ms{52.96}{2.09} & \ms{55.04}{0.62} & \ms{54.20}{0.77} & \ms{54.03}{0.69} \\
    High Gamma, KL       & \ms{77.62}{2.34} & \ms{78.28}{1.71} & \ms{78.56}{0.74} & \ms{78.15}{0.89} & \ms{77.93}{0.92} \\
    High Gamma, $\alpha$ & \ms{77.39}{1.05} & \ms{77.74}{0.95} & \ms{78.33}{1.82} & \ms{79.37}{2.02} & \ms{79.17}{1.53} \\
    SEED, KL       & \ms{68.27}{0.93} & \ms{68.70}{0.62} & \ms{69.74}{1.49} & \ms{70.38}{1.72} & \ms{70.31}{1.29} \\
    SEED, $\alpha$ & \ms{69.05}{1.44} & \ms{69.46}{1.09} & \ms{69.82}{1.10} & \ms{69.85}{0.60} & \ms{69.33}{0.92} \\
    \bottomrule
  \end{tabular}
\end{table}

\begin{table}[t]
  \caption{Training time of each method. For gradient-based automatic augmentation, the policy search is run until validation performance stabilizes.}
  \label{tab:time}
  \scriptsize
  \begin{tabular}{l|ccc}
    \toprule
    Method & BCI IV-2a (min) & High Gamma (hr) & SEED (hr) \\
    \midrule
    AutoDO  & 45.6 & 8.41 & 17.27 \\
    DADA    & 13.8 & 3.34 & 6.10 \\
    CADDA   & 19.5 & 4.62 & 9.38 \\
    SAM     & 15.3 & 3.52 & 8.25 \\
    DRO-WGF & 17.0 & 4.23 & 8.96 \\
    \midrule
    $\text{PMDV}_{\mathrm{KL}}$ & 12.1 & 3.07 & 6.43 \\
    $\text{PMDV}_\alpha$        & 15.3 & 4.20 & 8.59 \\
    \bottomrule
  \end{tabular}
\end{table}

\paragraph{Adversarial Examples.} Adversarial examples are perturbed segments $\bm{x}'$ with $D(\bm{x},\bm{x}')\le\epsilon$ for a distance $D$ that induce misclassification ($f_{\bm{\theta}}(\bm{x})\neq f_{\bm{\theta}}(\bm{x}')$). We run white-box attacks against each trained decoder: the PGD $\ell_\infty$ attack~\cite{madry2018towards} with radius $\epsilon\in\{0.02,0.1\}$ on the normalized segments (20 steps, step size $\epsilon/8$, 5 random restarts), and the C\&W $\ell_2$ attack~\cite{carlini2017towards} (1000 iterations, confidence $\kappa=0$), for which we report accuracy on adversarial examples with $\ell_2$ norm at most $0.02\sqrt{d}$, i.e., a root-mean-square perturbation of 0.02 per entry. Results are given in Table~\ref{tab:adv}. Under PGD with $\epsilon=0.02$, the strongest augmentation baseline retains 31.38\%, 42.51\% and 16.73\% accuracy on BCI IV-2a, high gamma and SEED, whereas $\text{PMDV}_{\mathrm{KL}}$ retains 42.81\%, 56.94\% and 19.60\%, and $\text{PMDV}_\alpha$ retains 42.20\%, 58.15\% and 18.84\%. Under the C\&W attack, the accuracy of the best PMDV variant differs from that of the strongest baseline by $+3.65$, $+8.87$ and $+1.87$ points.

\subsection{Ablation and Sensitivity Analysis}
\label{sec:ablation}

\paragraph{Components.} Table~\ref{tab:ablation} isolates the components of PMDV: learning only the per-sample shifts with $\sigma^2$ fixed at $\rho^2$; learning only the variances with $\bm{\mu}_j$ fixed at $\bm{x}_j$; and the plain precision update of Eq.~\ref{eq:prec} instead of the positivity-preserving form of Eq.~\ref{eq:pos}. Learning the worst-case distribution improves accuracy over Gaussian noise by 1.26, 0.20 and 1.26 points for $\text{PMDV}_{\mathrm{KL}}$.

\paragraph{Hyperparameter Sensitivity.} Table~\ref{tab:sens} reports validation accuracy as $\eta$, $\alpha$ and $K$ vary one at a time. Accuracy varies by at most 1.26 points over the $\eta$ grid and 1.68 points over the $\alpha$ grid. Increasing $K$ from 2 to 10 changes accuracy by 0.28--2.04 points, and we use $K=6$, which balances accuracy against training time (Table~\ref{tab:time}).

\paragraph{Evolution of the Worst-case Distribution.} Fig.~\ref{fig:tsne} visualizes with t-SNE the decoder features of samples drawn along the trajectories of the per-sample means $\bm{\mu}_j$ after 3 and 10 distribution updates.

\subsection{Computational Cost}
\label{sec:cost}

Table~\ref{tab:time} reports training times measured on a single NVIDIA RTX Pro 5000 GPU (48\,GB). Each PMDV distribution update obtains the input gradients from the same backward pass as the decoder step (Algorithm~\ref{alg:pmdv}), and the KL and R\'enyi updates are closed-form elementwise operations of equal cost.

%% ===========================================================================
\section{Conclusion}
%% ===========================================================================

In this work, we propose a principled framework to enhance the robustness of EEG decoding models with effective distributionally modeling of data variances. The approach reformulates the robust evolution objective as a bi-level optimization problem, wherein the inner loop optimizes the EEG decoder across an ambiguous set of neighboring data distributions rather than the training data itself. To enable tractable solutions, we model the neighborhood distribution as family of exponential distributions and perform update of the corresponding canonical parameters utilizing natural gradient descent. Extensive evaluations demonstrate the robustness improvement of the proposed approach under a wide range of signal corruptions and adversarial attacks. The proposed model consistently outperforms competitive baselines following the different ablation configurations, with particularly pronounced gain in low-data regimes.

\section*{GenAI Usage Disclosure}

The authors affirm that the core research concept, research questions, and methodological formulations were developed by the human authors. The initial manuscript draft was also written by the authors. Generative AI tools were used primarily for language polishing, grammatical correction, and general LaTeX formatting. For implementation, the core model package and its primary structure were initially designed and written by the authors, after which AI-assisted coding tools were used for code refinement and cleanup. AI tools were also used to edit or streamline some repetitive experimental notebook code. All scientific decisions, methodological contributions, experimental design, analysis, and final verification of the manuscript and code were performed by the authors. 

\begin{comment}
\section*{Ethics Statement}

This work does not raise specific ethical concerns. All datasets used in the experiments are publicly available, and their original sources are appropriately cited. The study does not involve the collection of new human-subject data, private information, or personally identifiable information. The authors are not aware of any conflicts of interest related to this work.
\end{comment}

\balance
\bibliographystyle{plainnat}
\bibliography{references}

\end{document}